\documentclass[aps,pra,twocolumn,superscriptaddress,10pt,longbibliography]{revtex4-2}
\usepackage{amsmath,amssymb}
\usepackage{graphicx}
\usepackage{physics}
\usepackage{amsthm}
\usepackage{CJKutf8}
\usepackage{etoolbox}
\usepackage[hypertexnames=false]{hyperref}

\newcommand{\ACDProb}{\mathsf{ACD}[B_{\min},\Delta\omega]}
\newcommand{\ACDProbDisc}{\mathsf{ACD}[B_{\min},\{\omega_f\}]}

\newtheorem{theorem}{Theorem}
\theoremstyle{definition}
\newtheorem{definition}{Definition}

\makeatletter
\def\maketitle{
\@author@finish
\title@column\titleblock@produce
\suppressfloats[t]}
\makeatother

\newcommand{\mytitle}{Quantum-computing-enhanced displacement sensing}

\title{\mytitle}
\date{\today}

\newcommand{\affA}{Institute of Physics, University of Amsterdam, Science Park 904, 1098 XH Amsterdam, the Netherlands}
\newcommand{\affB}{QuSoft, Science Park 123, 1098 XG Amsterdam, the Netherlands}
\newcommand{\affC}{Joint Center for Quantum Information and Computer Science,
NIST/University of Maryland, College Park, MD, 20742, USA}
\newcommand{\affD}{Joint Quantum Institute, NIST/University of Maryland, College Park, MD, 20742, USA}

\begin{document}

% Exclude the main text from the table of contents.
\let\savedaddcontentsline\addcontentsline
\renewcommand{\addcontentsline}[3]{%
  \ifstrequal{#1}{toc}{}{%
    \savedaddcontentsline{#1}{#2}{#3}%
  }%
}

\title{Quantum-computing-enhanced displacement sensing}

\author{Liam~J.~Bond}\affiliation{\affA}\affiliation{\affB}\affiliation{\affC}\affiliation{\affD}
\author{Haoqing Zhang}\affiliation{\affC}\affiliation{\affD}
\author{\begin{CJK}{UTF8}{gbsn}Yu-Xin~Wang (王语馨)\end{CJK}}\affiliation{\affD}
\author{Arghavan Safavi-Naini}\affiliation{\affA}\affiliation{\affB}
\author{Alexey V. Gorshkov}\affiliation{\affC}\affiliation{\affD}

\begin{abstract}
Detecting an AC signal whose amplitude, frequency, and phase are unknown is a ubiquitous sensing task. 
When using a continuous-variable (CV) sensor, AC signals can drive a phase-space displacement. 
For such AC displacement sensing we establish a fundamental lower bound, the \emph{Grover-Heisenberg limit for displacements} (GHL-D), on the protocol duration $\tau$. 
At sufficiently large occupation and broad frequency bandwidth, $\tau=\Omega(|\Delta\omega|^{1/2}B_{\min}^{-3/2}n^{-3/4})$, where $B_{\min}$ is the minimum signal amplitude, $|\Delta\omega|$ is the bandwidth and $n$ is an occupation constraint applied to the sensor.
We also establish a second lower bound which is stronger than the GHL-D for low-frequency signals. 
We introduce protocols that attain the stronger of the two bounds up to polylogarithmic factors when $n \gtrsim 1$, and which outperform a sequential-search benchmark in broadband regimes where the GHL-D is strongest. 
If the CV sensor and any auxiliary oscillators evolve during signal acquisition unitarily under Gaussian controls, we prove that the broadband GHL-D scaling is unattainable, even with non-Gaussian input states. 
Our work identifies an advantage from going beyond coherent Gaussian control during signal acquisition, and connects quantum-computing-enhanced AC sensing to CV displacement sensing. 
\end{abstract}

\maketitle

Scientific and technological progress is driven by advances in metrology. When sensing with classical reference states, quantum fluctuations impose a limit on the attainable measurement precision, known as the standard quantum limit (SQL). Quantum resources, such as squeezing or entanglement, can surpass the SQL to obtain the so-called Heisenberg limit~\cite{giovannettiQuantumenhancedMeasurementsBeating2004}. Such quantum-enhanced metrology has been demonstrated for sensing tasks including magnetometry~\cite{wasilewskiQuantumNoiseLimited2010,sewellMagneticSensitivityProjection2012}, electrometry~\cite{faconSensitiveElectrometerBased2016}, force sensing~\cite{gilmoreQuantumenhancedSensingDisplacements2021,valahuQuantumenhancedMultiparameterSensing2025,wolfMotionalFockStates2019a}, gravitational-wave detection~\cite{aasiEnhancedSensitivityLIGO2013,ganapathyBroadbandQuantumEnhancement2023} and single-photon scattering detection~\cite{hempelEntanglementenhancedDetectionSinglephoton2013}. 

A typical quantum-enhanced sensing protocol is built from four steps: (i) initialization of the sensor, (ii) exposure to the signal of interest, (iii) measurement of the sensor, and (iv) classical processing of the measurement outcomes~\cite{degenQuantumSensing2017,marciniakOptimalMetrologyProgrammable2022}. This structure raises a natural question: can quantum information processing be incorporated during the signal acquisition stage to enhance the metrological capabilities of quantum sensors?

The development of the \emph{quantum-search sensing} (QSS) protocol by Allen et al.~\cite{allenQuantumComputingEnhanced2025} for detecting AC signals demonstrates that quantum computation can enhance quantum sensing protocols. QSS uses Grover's algorithm to perform Heisenberg-limited sensing in parallel across a broad frequency band, obtaining a quadratic speedup over a more conventional sequential search protocol. Recent proof-of-concept experiments have demonstrated QSS~\cite{xu2026,ouellet2026}. An analog coherent-control approach with near-optimal scaling has also been proposed~\cite{pollorenoSimpleBroadbandSignal2026}. More broadly, quantum-computing enhanced sensing has been recently developed for tasks including binary classification with qubit and continuous-variable (CV) sensors~\cite{senQuantumSensorsThat2026,prabhuQuantumComputationalDisplacement2026}, learning properties of classical signals~\cite{kannanExponentialQuantumAdvantage2026}, discrete-frequency sensing~\cite{chenSensingFrequenciesDiscrete2026,liuOptimalQuantumSensing2026} and dark matter searches~\cite{baoQuantumComputingEnhanced2026,bogoradGroverAcceleratedSearchDark2026}.

AC signals can couple to qubits, as considered in Ref.~\cite{allenQuantumComputingEnhanced2025}, but also to CV systems. Applications of AC sensing with CV sensors include gravitational-wave detection~\cite{aasiEnhancedSensitivityLIGO2013,ganapathyBroadbandQuantumEnhancement2023}, dark matter searches~\cite{carneyUltralightDarkMatter2021,zhengQuantumenhancedDarkMatter2025,braggioQuantumEnhancedSensingAxion2025,dixitSearchingDarkMatter2021,backesQuantumEnhancedSearch2021,malnouSqueezedVacuumUsed2019}, and quantum-logic-enabled spectroscopy~\cite{Hume2011,Vybornyi2026}. CV sensors can be realized in experimental platforms such as trapped ions~\cite{gilmoreAmplitudeSensingZeroPoint2017,gilmoreQuantumenhancedSensingDisplacements2021}, macroscopic mechanical resonators~\cite{mollerQuantumBackactionevadingMeasurement2017}, optomechanical cavity systems~\cite{masonContinuousForceDisplacement2019} and superconducting circuits~\cite{prabhuQuantumComputationalDisplacement2026,dixitSearchingDarkMatter2021}. 

Despite the ubiquity of CV sensors, the QSS protocol and accompanying fundamental \emph{Grover-Heisenberg limit} of Ref.~\cite{allenQuantumComputingEnhanced2025}, and the sensitivity--bandwidth tradeoffs investigated in Ref.~\cite{Polloreno2023}, apply primarily to qubit sensors. For CV sensors that detect a phase-space displacement, the signal couples to unbounded quadrature operators. As such, the qubit bounds and protocols do not apply directly. On the CV sensing side, waveform detection limits do apply~\cite{tsangFundamentalQuantumLimits2012}. More specifically, strategies to extend the accessible frequency range have also been demonstrated with CV sensors~\cite{wuWidebandElectricField2025,hoPersistentQuantumEnhancedFrequency2026}, and Grover-accelerated displacement sensing using a cavity sensor coupled to a qubit register has been proposed~\cite{bogoradGroverAcceleratedSearchDark2026}. However, rigorously establishing the optimal sensing-time scaling for AC displacement detection with CV sensors, through general lower bounds and matching sensing protocols, remains an open problem. 

\begin{figure*}
\centering
\includegraphics{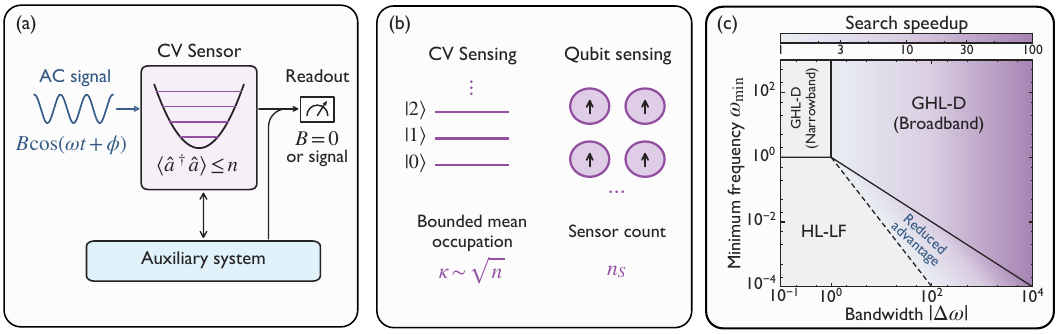}
\caption{\textbf{AC Displacement Sensing}. \textbf{(a)} An unknown signal $B\cos(\omega t+\phi)$ drives a displacement of the CV sensor. An auxiliary system is used for coherent control and quantum computation. The AC Displacement Sensing problem is to determine the existence of the signal. Although formulated as a decision problem, a protocol that solves the AC Displacement Sensing problem can be used as a subroutine to perform parameter estimation of the signal's amplitude or frequency~\cite{allenQuantumComputingEnhanced2025}. \textbf{(b)} For CV displacement sensing, we constrain the sensor's mean occupation, $\bra{\Phi(t)} \hat{n} \ket{\Phi(t)} \leq n$ for an occupation budget $n$, for signal instances specified in Eq.~\eqref{eq:resource}. The norm of the displacement generator acting on the constrained state is bounded as $\|\hat{x} \ket{\Phi(t)} \| \leq \kappa \equiv \sqrt{n} + \sqrt{n+1}$. The parameter $\kappa$ is analogous to the number of qubits, $n_S$, in AC sensing using qubits. \textbf{(c)} Sketch of the expected search advantage provided by the Grover-Heisenberg Limit for Displacements (GHL-D) over sequential searches, which divide the frequency interval into bins and test each sequentially using a single interrogation at a fixed trial frequency. The frequency axes are in units of $\kappa B_{\min}$. When $|\Delta\omega|\gg B_{\min}\kappa$ and $\omega_{\min}\gtrsim(B_{\min}\kappa)^2/|\Delta\omega|$, the GHL-D is the strongest general lower bound. It scales as the square root of the bandwidth, in contrast to the sequential-search lower bound which scales linearly. }
\label{fig:schematic}
\end{figure*}

In this work, we use quantum information processing to enhance the metrological capabilities of CV displacement sensors. We consider a detection problem, the \emph{AC Displacement Sensing Problem}, that occurs when a CV phase-space displacement is driven by an oscillating signal whose strength, frequency and phase are all unknown. We derive a fundamental lower bound, the \emph{Grover-Heisenberg limit for displacements} (GHL-D), on the sensing time required to detect the existence of the AC signal. The GHL-D bounds protocols that include auxiliary systems of arbitrary type and size, and mid-circuit measurement and feedforward operations. 

The qubit-sensor results of Ref.~\cite{allenQuantumComputingEnhanced2025} cannot be applied directly because the unknown displacement is generated by quadrature operators that are unbounded. We circumvent this by constraining the sensor's mean occupation throughout the protocol, and derive a resulting tradeoff between occupation, bandwidth and sensing time. In particular, in the broadband regime our GHL-D lower bound scales only with the square root of the bandwidth. 

In the parameter regimes where the GHL-D lower bound is attainable, we provide a protocol that achieves it up to polylogarithmic factors in $|\Delta\omega|/(B_{\min} \sqrt{n})$. The protocol transduces the oscillator signal onto an auxiliary qubit, which allows us to apply the qubit QSS protocol of Ref.~\cite{allenQuantumComputingEnhanced2025}. Our protocol demonstrates that despite the CV sensor’s infinite-dimensional Hilbert space, mapping the signal onto a single qubit is sufficient to attain the lower bound. In regimes where the GHL-D is not attainable, we derive separate lower bounds and provide protocols that attain their scaling. Together, these results establish matching lower and upper bounds on the sensing time to solve the AC Displacement Sensing Problem, up to polylogarithmic factors and for mean sensor occupation budgets $n \gtrsim 1$. 

To benchmark our quantum-computing enhanced protocols we compare against two restricted sensing models. The first divides the frequency interval into contiguous bins, sequentially searching each bin with a single interrogation at a fixed trial frequency. For this model we establish a lower bound on the duration that scales linearly with the bandwidth in the broadband regime. The second consists of protocols where, during signal acquisition, the sensor and any auxiliary oscillators are controlled using only coherent Gaussian operations. For such protocols, we prove that the broadband GHL-D scaling is unattainable, regardless of the initial state. This establishes a separation between arbitrary joint Gaussian control and the sensor-auxiliary qubit control that is used by our protocol. 

Finally, we consider a variant of the AC Displacement Sensing problem where the unknown frequency is drawn from a set of known frequencies. We propose a proof-of-concept protocol that solves this discrete sensing task under the additional assumption that the signal's amplitude is known. The protocol uses a dispersive collective spin-oscillator interaction, which makes it well-suited for experimental realization.

\section{AC Displacement Sensing}\label{sec:AC_displacement_sensing}

We consider a classical AC signal,
\begin{align}
 B(t) = B\cos(\omega t+\phi),
 \label{eq:signal}
\end{align}
where $B>0$ is the amplitude, $\omega$ the frequency, and $\phi$ the phase. We assume that the frequency originates from a frequency band that is known a priori, 
\begin{align}
    \Delta\omega = [ \omega_{\min}, \omega_{\max} ],
\end{align}
with $0 < \omega_{\min} < \omega_{\max}$. We denote the bandwidth by $|\Delta\omega| = \omega_{\max} - \omega_{\min}$. In the following sections we take the frequency band to be continuous, and discuss the case of discrete frequencies later in Sec.~\ref{sec:discrete}. 

A ubiquitous metrological task is to detect the existence of $B(t)$. As sketched in Fig.~\ref{fig:schematic}(a), we use a CV sensor that is displaced when exposed to the signal. Similarly to Ref.~\cite{allenQuantumComputingEnhanced2025}, the task can be formulated as a decision problem: 
\begin{definition}[$\ACDProb$]
    The AC Displacement Sensing Problem is to distinguish between 
    \begin{align}
     \hat{H}_{\rm s}(t)=
     \begin{cases}
     B(t) \hat{x}, &\text{YES},\\
     0,&\text{NO},
     \end{cases}
     \label{eq:H_s}
    \end{align}
    with success probability at least $2/3$, and with the guarantees that $B\geq B_{\min}$, $\omega \in \Delta\omega$, $\phi \in [0,2\pi)$. 
\end{definition}
The parameters $B_{\min}$, $\omega_{\min}$ and $\omega_{\max}$ define a particular instance of the AC Displacement Sensing Problem. In this manuscript we set $\hbar = 1$. We use the dimensionless quadratures $\hat{x} = \hat{a}^\dagger + \hat{a}$ and $\hat{p} = i(\hat{a}^\dagger - \hat{a})$, with creation and annihilation operators obeying $[\hat{a},\hat{a}^\dagger] = 1$, so that $[\hat{x},\hat{p}] = 2i$. The coupling in $\hat{H}_s(t)$ is relevant for AC signals such as electric fields~\cite{gilmoreQuantumenhancedSensingDisplacements2021}, RF signals~\cite{bagciOpticalDetectionRadio2014} and mechanical vibrations~\cite{krauseHighresolutionMicrochipOptomechanical2012}. 

The central question of this manuscript is: what are the fundamental lower bounds on the time that is required to solve $\ACDProb$, and what are protocols that attain the lower bounds? Unless explicitly restricted, we permit auxiliary systems of arbitrary size and type (e.g.~qudits and/or oscillators), mid-circuit measurement, and both feed-forward and feedback operations. Because we can always enlarge the auxiliary system and purify, it suffices to consider a pure joint state $\ket{\Phi(t)}$ evolving coherently under
\begin{align}
    \hat{H}(t) = \hat{H}_s(t) + \hat{K}(t), \label{eq:H}
\end{align}
where $\hat{K}(t)$ describes all (signal-independent) control operations, followed by a final measurement. This setting is sketched in Fig.~\ref{fig:schematic}(a). We assume that control operations, including state preparation and readout, can be arbitrarily fast. The protocol duration $\tau$ therefore includes all signal-acquisition and waiting periods.

Because the CV Hilbert space is infinite-dimensional, without any additional constraints, protocols can solve $\ACDProb$ from arbitrarily short exposures to the signal. To exclude this possibility we require that, for all NO signals, and for all YES signals with $B_{\min} \leq B \leq |\Delta\omega|$, the joint state must satisfy
\begin{align}
 \bra{\Phi(t)}\hat{n}\ket{\Phi(t)} \leq n
 \label{eq:resource}
\end{align}
at all times. Here, $\hat{n} = \hat{a}^\dagger\hat{a}$ is the number operator acting on the CV sensor, and $n>0$ is a constant that defines the occupation budget. 

For signals with $B > |\Delta\omega|$, in Sec.~\ref{sec:bounds} we derive lower bounds on the protocol duration using only the occupation constraint on NO signals. In Sec.~\ref{sec:protocols} we construct protocols that attain the stronger of these bounds for $n \geq 1$, again without constraining occupation on these YES signals. Although strictly weaker than applying the occupation constraint to all $B \geq B_{\min}$, it therefore suffices to impose the YES occupation constraint only for $B_{\min}\leq B\leq|\Delta\omega|$.

\section{Lower bounds on solving AC Displacement Sensing}

In this section we establish fundamental lower bounds on the minimum duration for any protocol to solve $\ACDProb$. We then establish lower bounds for protocols that are restricted to (i) sequentially searching the frequency interval, and (ii) coherent Gaussian controls on the sensor and any auxiliary CV modes.

\subsection{Fundamental lower bounds}\label{sec:bounds}

We begin by establishing the following fundamental lower bound: 
\begin{theorem}[Grover-Heisenberg for displacements]\label{thm:ghl_d}
Any protocol that solves $\ACDProb$ while respecting the resource constraint of Eq.~\eqref{eq:resource} requires
\begin{align}
 \tau = \Omega\!\left( \frac{1}{B_{\min}\kappa} \sqrt{ \left\lceil \frac{|\Delta\omega|}{B_{\min}\kappa} \right\rceil } \right),
 \label{eq:GHL_D}
\end{align}
where $\kappa = \sqrt{n} + \sqrt{n+1}$ with $n$ the occupation budget. 
\end{theorem}
We call this lower bound the \emph{Grover-Heisenberg limit for displacements} (GHL-D). It applies to any instance of $\ACDProb$. The proof is given in the Supplemental Material~\cite{supp}. 

For CV displacement sensing, the quantity $\kappa$ plays an analogous resource role to the number of qubits, $n_S$, in qubit sensing. Indeed, replacing $\kappa$ with $n_S$ yields the qubit GHL of Ref.~\cite{allenQuantumComputingEnhanced2025}. This is because $\kappa$ and $n_S$ bound the response of the signal generator in CV displacement sensing and qubit sensing, respectively. For a CV displacement sensor, from the triangle inequality and the occupation budget of Eq.~\eqref{eq:resource} we have
\begin{align}
 \|\hat{x}\ket{\Phi(t)}\| &\leq \|\hat{a}\ket{\Phi(t)}\| + \|\hat{a}^\dagger\ket{\Phi(t)}\|  \leq \kappa.
 \label{eq:kappa}
\end{align}
For qubit sensors, $\| \sum_{i=1}^{n_S} \hat{\sigma}^z_i \| \propto n_S$. This resource comparison is sketched in Fig.~\ref{fig:schematic}(b). 

For $\kappa \gg 1$, in the broadband regime $|\Delta\omega| \gg B_{\min}\kappa$, the GHL-D of Eq.~\eqref{eq:GHL_D} reduces to
\begin{align}
    \tau = \Omega( |\Delta\omega|^{1/2} B_{\min}^{-3/2} n^{-3/4} ), 
\end{align}
which scales only with the square root of the bandwidth. On the other hand, in the narrowband regime where $|\Delta\omega| \ll B_{\min}\kappa$, the GHL-D of Eq.~\eqref{eq:GHL_D} reduces to a bound that is independent of the bandwidth,
\begin{align}
    \tau = \Omega(B_{\min}^{-1}n^{-1/2}),
    \label{eq:GHL_D_narrowband}
\end{align}
where we again assumed $\kappa \gg 1$. The narrowband scaling coincides with that of known-frequency displacement sensing~\cite{gilmoreQuantumenhancedSensingDisplacements2021,wolfMotionalFockStates2019a}. 

Although the GHL-D applies to all instances of $\ACDProb$, we derive a second fundamental lower bound that, for certain problem instances, is stronger: 
\begin{theorem}[Low-frequency Heisenberg limit]\label{thm:hl_lf}
Any protocol that solves $\ACDProb$ while respecting the resource constraint of Eq.~\eqref{eq:resource} requires
\begin{align}
 \tau = \Omega\!\left( \frac{1}{\sqrt{B_{\min}\kappa \omega_{\min}}} \right).
 \label{eq:hl_lf}
\end{align}
\end{theorem}
The proof is given in the Supplemental Material~\cite{supp}. We call this the low-frequency Heisenberg limit (HL-LF) because it is parametrically stronger than the GHL-D when $\omega_{\min} \ll \min(B_{\min} \kappa, B_{\min}^2 \kappa^2/|\Delta\omega|)$. This occurs in the quasi-static regime, where the lowest-frequency signals vary slowly over the relevant sensing duration. The HL-LF reflects the difficulty of detecting a slowly varying signal $B(t)$ whose phase $\phi$ is unknown: when $\phi = \pi/2$ the signal is initially zero, with a magnitude that grows slowly during signal acquisition. Because protocols must succeed at any phase, this slow growth bottlenecks the sensing duration. 

The HL-LF applies to both oscillator and qubit sensors (by replacing $\kappa$ with $n_S$). The qubit bound also follows from general Hamiltonian-discrimination limits~\cite{aharonovMeasuringEnergyEstimating2002}. A minimum interrogation time with the same amplitude–frequency scaling was previously derived for a sinusoidal qubit signal starting at zero~\cite{songTemporalResolutionLimit2025}. The HL-LF therefore establishes an occupation-constrained CV lower bound on protocol duration for quasi-static AC detection with arbitrary quantum control and ancilla resources.

Fig.~\ref{fig:schematic}(c) sketches a comparison of the two lower bounds for a particular problem instance of $\ACDProb$. The HL-LF bound is stronger when $\omega_{\min} \lesssim \min(B_{\min}\kappa,(B_{\min}\kappa)^2/|\Delta\omega|)$. Above this crossover, the GHL-D is stronger, and has narrowband and broadband regimes.

\subsection{Bounds for restricted sensing models}\label{sec:restricted_sensing}

Next, we establish lower bounds for two restricted sensing models. These provide a benchmark for the generic GHL-D of Theorem~\ref{thm:ghl_d} and HL-LF of Theorem~\ref{thm:hl_lf}.
The first is a sequential scan across the frequency band:
\begin{theorem}[Sequential search]\label{thm:sequential}
    Consider a sequential scan of contiguous frequency bins, each tested by a single uninterrupted interrogation with control Hamiltonian $\hat{K}_j = \omega_j \hat{n}$, where the fixed trial frequency $\omega_j$ lies in the $j$th bin. Each test must distinguish NO from every allowed YES signal in its bin with probability at least $2/3$. Any such protocol that solves $\ACDProb$ while respecting the resource constraint of Eq.~\eqref{eq:resource} requires
    \begin{align}
     \tau = \Omega\!\left( \frac{1}{B_{\min}\kappa} \left\lceil\frac{|\Delta\omega|}{B_{\min}\kappa} \right\rceil \right).
     \label{eq:sequential_HL}
    \end{align}
\end{theorem}
The proof is given in the Supplemental Material~\cite{supp}. The strategy is to establish that each interrogation requires $T = \Omega((B_{\min}\kappa)^{-1})$, and can uniformly test a contiguous bin of width at most $O(B_{\min}\kappa)$. Covering the frequency interval therefore requires $\Omega(\lceil|\Delta\omega|/(B_{\min}\kappa)\rceil)$ bins. Multiplying the minimum interrogation duration by the required number of bins gives Eq.~\eqref{eq:sequential_HL}. For $n \geq 1$, in the broadband regime $|\Delta\omega| \gg B_{\min}\kappa$, this becomes $\tau = \Omega(|\Delta\omega|n^{-1}B_{\min}^{-2})$. 

Fig.~\ref{fig:schematic}(c) compares the sequential-search bound with the GHL-D and HL-LF. In the broadband regime, the sequential-search bound grows linearly with bandwidth, whereas the GHL-D grows only as its square root. As $\omega_{\min}$ decreases and the HL-LF becomes stronger than the GHL-D, the time needed to detect the lowest-frequency signals increases, reducing the separation from the sequential-search bound. The separation between these lower bounds closes when the HL-LF reaches the sequential-search bound, at $\omega_{\min} \sim (B_{\min}\kappa)^3/ |\Delta\omega|^2$. In the narrowband regime, the GHL-D and sequential-search bound have the same scaling.

Finally, we consider protocols whose control operations are restricted to joint Gaussian operations on the CV sensor and auxiliary CV modes: 
\begin{theorem}[Gaussian controls]\label{thm:gaussian}
Any protocol that solves $\ACDProb$ using a CV sensor and any finite number of auxiliary CV modes that, between initialization and final measurement, evolve unitarily under at most quadratic, signal-independent controls, while respecting the resource constraint of Eq.~\eqref{eq:resource}, requires
\begin{align}
 \tau = \Omega\left( \frac{|\Delta\omega|}{B_{\min}^{2}\kappa^{2}} \right).
 \label{eq:gaussian_control_time}
\end{align}
\end{theorem}
The proof is given in the Supplemental Material~\cite{supp}. Although the bound does not cover adaptive controls, it does apply to arbitrary (signal-independent) initial states and final measurements. As such, an immediate corollary is that non-Gaussian initial state preparation alone is insufficient to attain the broadband GHL-D. This contrasts with sensing tasks where the signal has a known frequency, or is time independent, for which Heisenberg scaling can be attained through an appropriately prepared probe state without additional control during signal acquisition~\cite{bondDisplacement2026,wolfMotionalFockStates2019a,duivenvoordenSingleModeDisplacementSensor2017,valahuQuantumenhancedMultiparameterSensing2025,grochowskiOptimalPhaseinsensitiveForce2025}. 

The Gaussian sensor control model is particularly relevant to recent trapped-ion experiments which use Fock-state probes and Gaussian motional control during signal acquisition~\cite{hoPersistentQuantumEnhancedFrequency2026}. Under the same occupation constraint, the sensing strategy used in Ref.~\cite{hoPersistentQuantumEnhancedFrequency2026} therefore cannot attain the broadband GHL-D scaling when applied to $\ACDProb$.

\section{Optimal protocols for AC Displacement Sensing}\label{sec:protocols}

\begin{figure*}
\centering
\includegraphics{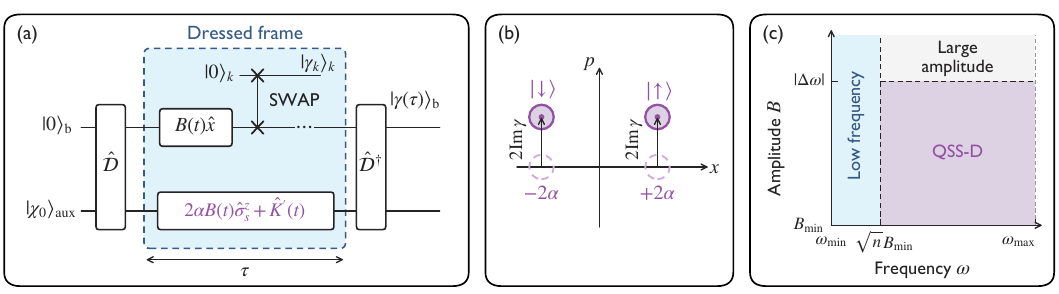}
\caption{\textbf{Transduction circuit for displacement sensing at the GHL-D}. \textbf{(a)} Circuit diagram of the transduction circuit: apply a spin-dependent force, expose the CV sensor to the signal while applying the required dressed controls, and undo the first spin-dependent force. A dressed-SWAP gate is used to transfer residual motion to an auxiliary oscillator. \textbf{(b)} Conditional oscillator centers initially at $\langle\hat{x}\rangle = \pm 2\alpha$. Dashed and solid circles show the reference and displaced states, respectively. \textbf{(c)} Sketch of parameter regimes in which the low-frequency, large-amplitude, and QSS-D protocols detect a signal for a particular instance of $\ACDProb$. We assume $n \geq 1$, $\omega_{\min} < B_{\min} \sqrt{n} < \omega_{\max}$, and $B_{\min} < |\Delta\omega|$. The low-frequency protocol covers all amplitudes $B\geq B_{\min}$ below the frequency cutoff $B_{\min} \sqrt{n}$. Above this cutoff, the large-amplitude protocol covers $B \geq |\Delta\omega|$ and QSS-D covers $B_{\min} \leq B \leq |\Delta\omega|$. For ideal controls, the composed sensing protocol attains the lower bounds up to logarithmic factors.}
\label{fig:transduction}
\end{figure*}

We now show that the GHL-D and HL-LF lower bounds are attainable. We construct three sensing subroutines, each of which attains the strongest lower bound scaling in a specific region of parameter space. The full algorithm runs each subroutine sequentially until a signal is detected, or until all have returned NO. For $n \geq 1$ this covers the full permitted parameter space for any instance of $\ACDProb$. The regime that each subroutine covers is sketched in Fig.~\ref{fig:transduction}(c) for a particular instance of $\ACDProb$. 

When the three subroutines are run sequentially, the total protocol duration is $\widetilde{O}(\max\{(B_{\min}\kappa)^{-1}\sqrt{\lceil|\Delta\omega|/(B_{\min}\kappa)\rceil},(B_{\min}\kappa\omega_{\min})^{-1/2}\})$. The tilde suppresses polylogarithmic factors in $|\Delta\omega|/(B_{\min} \sqrt{n} )$. The maximum is only over two terms because the large-amplitude subroutine contributes $O((B_{\min}\kappa)^{-1})$, which is absorbed into the first term as the ceiling factor is at least one. For $ n \geq 1$ the total protocol duration matches the stronger of the two lower bounds from Sec.~\ref{sec:bounds}, up to polylogarithmic factors in $|\Delta\omega|/(B_{\min} \sqrt{n})$.

\subsection{Low-frequency regime} 

In the low-frequency regime $\omega \leq B_{\min} \sqrt{n}$, the signal can be detected in time
\begin{align}
    \tau = O((B_{\min} \kappa \omega_{\min})^{-1/2}). 
    \label{eq:protocol:low_frequency}
\end{align}
The subroutine is constructed in the Supplemental Material~\cite{supp}. It operates by transducing the signal onto an auxiliary qubit prepared in $\ket{+}$. The qubit signal strength and the protocol duration are each independently and randomly drawn from appropriately defined uniform intervals. The randomization ensures that the protocol achieves a constant detection probability for any initial signal phase. After ending the signal transduction, we measure $\hat{\sigma}_x$. This protocol improves upon the $O(\omega_{\min}^{-1})$ low-frequency protocol duration of Ref.~\cite{allenQuantumComputingEnhanced2025}, and attains the scaling of Theorem~\ref{thm:hl_lf}.

\subsection{Large-amplitude regime} 

Outside the low-frequency regime, any signal with large amplitude, $B > |\Delta\omega|$, can be detected in time 
\begin{align}
    \tau = O\left( (B_{\min} \kappa)^{-1} \right).
    \label{eq:protocol:large_amplitude}
\end{align}
The subroutine is constructed in the Supplemental Material~\cite{supp}. It operates by preparing a squeezed-vacuum probe, tuning the oscillator's frequency to the midpoint of the remaining frequency interval above the low-frequency cutoff, performing signal acquisition, and then measuring whether the probe has returned to its initial state after undoing the known phase rotation. A random wait before preparing the probe ensures a constant detection probability for any initial phase. In this regime a single trial frequency suffices to test the remaining frequency band. The subroutine therefore uses the same preparation, interrogation and measurement steps as the sequential search discussed in Sec.~\ref{sec:restricted_sensing}.

\subsection{Quantum-search-sensing for displacements}\label{sec:qss_d}

In the remaining parameter space, i.e. outside both the low-frequency and large-amplitude regimes, for occupation budgets $n \geq 1$ the signal can be detected in time 
\begin{align}
 \tau = \widetilde{O} \left( \frac{1}{B_{\min} \sqrt{n}} \sqrt{\left\lceil \frac{|\Delta\omega|}{B_{\min} \sqrt{n}} \right\rceil} \right).
 \label{eq:qss_d_runtime}
\end{align}
We call this subroutine the \emph{quantum-search-sensing protocol for displacements} (QSS-D). It solves the bounded-amplitude version $B_{\min} \leq B \leq |\Delta\omega|$ of the AC Displacement Sensing Problem, outside of the low-frequency regime, while respecting the resource constraint of Eq.~\eqref{eq:resource}. We describe the subroutine below.

\subsubsection{Transduction and applying the qubit QSS}\label{sec:transduction}

In addition to the CV sensor, the QSS-D subroutine uses a set of auxiliary modes to receive residual occupation from the CV sensor, a register of auxiliary qubits to perform the quantum computational processing, and a single auxiliary qubit to receive the transduced signal. Mapping a CV signal onto auxiliary spins for readout is a well-established technique in platforms where direct motional readout is challenging such as trapped ions~\cite{gilmoreQuantumenhancedSensingDisplacements2021,Park2023quantumrabi,bondDisplacement2026}. Here, we additionally use the transduced signal for quantum computational processing during signal acquisition.

We begin by describing the circuit which transduces the signal from the CV sensor to the auxiliary qubit. As sketched in Fig.~\ref{fig:transduction}(a), the circuit consists of three steps:
\begin{align}
    \hat{U}_{\rm td} = \hat{\mathcal{D}}^\dagger \hat{U}[\hat{H}] \hat{\mathcal{D}}. 
\end{align}
The unitary $\hat{U}[\hat{H}]$ is generated by $\hat{H}$ of Eq.~\eqref{eq:H}. The unitary $\hat{\mathcal{D}} = \exp[\alpha \hat{\sigma}^z_s (\hat{a}^\dagger-\hat{a})]$ with $\alpha \in \mathbb{R}$ is a spin-dependent force (SDF) conditioned on the auxiliary qubit. We assume the SDF is instantaneous. Note that the SDF is outside the joint Gaussian control model of Theorem~\ref{thm:gaussian} because it couples the CV sensor to a qubit. 

To see why $\hat{U}_{\rm td}$ transduces the signal, we conjugate $\hat{H}$ by the SDFs to obtain the effective Hamiltonian
\begin{align}
 \hat{H}'(t) = B(t)\hat{x} + 2\alpha B(t)\hat{\sigma}^z_s + \hat{K}'(t), \label{eq:Hprime}
\end{align}
where we used $\hat{\mathcal{D}}^\dagger \hat{a} \hat{\mathcal{D}} = \hat{a} + \alpha \hat{\sigma}^z_s$. The second term in Eq.~\eqref{eq:Hprime} describes the signal acting on the qubit, as desired. The third term describes the control operations in the dressed frame, $\hat{K}'(t) = \hat{\mathcal{D}}^\dagger \hat{K}(t) \hat{\mathcal{D}}$. Provided that the lab-frame controls are chosen such that $\hat{K}'(t)$ does not act on the CV sensor, the dressed-frame Hamiltonian separates into oscillator and auxiliary-system terms. As such, the qubit's evolution is described by the transduced signal and dressed controls alone. 

Next, we determine the CV sensor's mean occupation. We assume that the CV sensor is initialized in the vacuum. At time $t$, the mean occupation of the sensor in the lab frame is
\begin{align}
    \langle \hat{n}(t) \rangle = \alpha^2 + \left| \gamma(t) \right|^2, 
\end{align}
where $\gamma(t) = -i \int_0^t du B(u)$. Note that the cross term vanishes because $\alpha$ is real and $\gamma(t)$ is imaginary. The first term is due to the SDF, and the second term to signal-induced motion. Note from $\hat{H}'(t)$ that the qubit's transduced signal is proportional to $\alpha$, with no amplification due to the accumulated displacement $\gamma(t)$. For a fixed mean-occupation budget $n$, $\gamma(t)$ therefore limits the largest choice of $\alpha$ that we can make without having the benefit of increasing the transduced qubit signal strength. 

To prevent $\gamma(t)$ from consuming the occupation budget, we interrupt the transduction circuit to periodically transfer the signal-induced motion to fresh auxiliary oscillators using dressed-frame SWAP gates. This removes the signal-induced motion while preserving the controlled displacement amplitude and the accumulated qubit signal. 

To describe the transduction protocol plus SWAPs, we consider a segment of duration $T$. The circuit begins in the lab frame with the system initialized in 
\begin{align}
 \ket{\psi(0)} = \hat{\mathcal{D}} \ket{0}_{\rm b} \ket{\chi(0)}_{\rm aux}.\label{eq:psi0}
\end{align}
Here, $\ket{\chi(0)}_{\rm aux}$ describes both the auxiliary qubit and the computational register used for the quantum-computational processing. We omit the state of the auxiliary oscillators as they do not change within a segment. In the SDF frame defined by $\ket{\psi'(t)} = \hat{\mathcal{D}}^{\dagger} \ket{\psi(t)}$, the initial state is 
\begin{align}
    \ket{\psi'(0)} = \ket{0}_{\rm b} \ket{\chi(0)}_{\rm aux}. \label{eq:psiprime0}
\end{align}
In the SDF frame, evolution is generated by $\hat{H}'(t)$ of Eq.~\eqref{eq:Hprime}. Provided that $\hat{K}'(t)$ acts only on the auxiliary qubit and computational register, the state at any time $0 \leq t \leq T$ is 
\begin{align}
 \ket{\psi'(t)} = \ket{\gamma(t)}_{\rm b} \ket{\chi(t)}_{\rm aux},
 \label{eq:td_product}
\end{align}
where $\gamma(t) = -i \int_{0}^t du B(u)$ is the coherent state amplitude and where we omitted a global phase. During the segment, $|\gamma(t)| \leq Bt \leq  B T$. We choose the control amplitude and segment duration to satisfy
\begin{align}
    |\alpha| = \frac{\sqrt{n}}{2}, \qquad T \leq \frac{|\alpha|}{|\Delta\omega|}. 
\end{align}
Recalling that the QSS-D operates for signals with $B_{\min} \leq B \leq |\Delta\omega|$, these choices for $|\alpha|$ and $T$ are sufficient to satisfy the occupation budget during the segment for any $n > 0$ because 
\begin{align}
    \langle \hat{n}(t) \rangle \leq \frac{n}{4} + |\Delta\omega|^2 T^2 \leq n. 
\end{align}

At the end of the segment, i.e. at $t = T$, we apply a dressed-frame SWAP which exchanges the sensor and the first auxiliary oscillator, 
\begin{align}
    {\rm SWAP} \ket{\gamma(T)}_{\rm b} \ket{0}_1  = \ket{0}_{\rm b} \ket{\gamma(T)}_1, 
\end{align}
where $\ket{0}_1$ is the initial state of the auxiliary oscillator. The dressed-SWAP leaves the auxiliary qubit and computational register unaffected. It moves the occupation due to $\gamma$ from the CV sensor to the auxiliary oscillator, without affecting the occupation due to $\alpha$. This is because we applied a dressed-SWAP, which in the lab frame is $\hat{\mathcal{D}} \, {\rm SWAP}\, \hat{\mathcal{D}}^\dagger$. 

Once the CV sensor's residual motion has been swapped, the transduction circuit resumes. SWAPs are performed using new or reset auxiliary oscillators after each segment of duration $T$. This ensures that the occupation budget is respected throughout the transduction circuit. After the final segment, applying $\hat{\mathcal{D}}^{\dagger}$ disentangles the sensor from the auxiliary qubit and register, completing the transduction circuit. We can then discard the sensor and auxiliary oscillators without changing the auxiliary-qubit and register state. 

Finally, we determine the total runtime of QSS-D by applying Theorem~S1 of Ref.~\cite{allenQuantumComputingEnhanced2025}, which describes the runtime of the qubit QSS protocol, to the transduced qubit signal in Eq.~\eqref{eq:Hprime}. The QSS's frequency condition $\omega \geq 2|\alpha|B_{\min}$ is satisfied because the frequencies that QSS-D must detect satisfy $\omega > B_{\min} \sqrt{n} = 2|\alpha|B_{\min}$. The additional qubit and register controls for qubit QSS are implemented via $\hat{K}'(t)$. In Sec.~\ref{sec:trotterization}, we describe how to implement these controls in the lab frame using Trotterization. Substituting the transduced minimum amplitude $2|\alpha|B_{\min}$ into the qubit QSS runtime bound gives the QSS-D subroutine duration
\begin{align}
    \tau = \widetilde{O}\!\left( \frac{1}{|\alpha|B_{\min}} \sqrt{\left\lceil \frac{|\Delta\omega|}{|\alpha|B_{\min}} \right\rceil} \right).
\end{align}
For $n \geq 1$, this establishes the runtime given in Eq.~\eqref{eq:qss_d_runtime}.

\subsubsection{Implementing the qubit QSS controls using Trotterization}\label{sec:trotterization}

Running the qubit QSS subroutine requires realizing controls via $\hat{K}'(t)$ to perform the quantum-computational processing. Specifically, Ref.~\cite{allenQuantumComputingEnhanced2025} uses quantum signal processing (QSP)~\cite{martynGrandUnificationQuantum2021} to construct a phase oracle to run Grover's algorithm. The construction uses single-qubit rotations and Ising interactions, with the latter of the form
\begin{align}
 \hat{K}_{\rm Ising} = \sum_i J_i \hat{\sigma}_i^x \hat{\sigma}_s^x.
 \label{eq:td_ising}
\end{align}
The Pauli operator $\hat{\sigma}_i^x$ acts on the computational register and $\hat{\sigma}_s^x$ on the auxiliary (sensing) qubit. As was the case for the SWAPs, realizing $\hat{K}_{\rm Ising}$ during signal acquisition requires realizing the lab-frame Hamiltonian $\hat{\mathcal{D}}\hat{K}_{\rm Ising}\hat{\mathcal{D}}^{\dagger}$. Depending on the experimental platform and the available interactions, this may be challenging. As such, in this subsection we provide a realization that uses Trotterization. 

We employ a two-step cycle of duration $\delta t$. In the lab frame, each cycle begins with the CV sensor in the vacuum and the auxiliary qubit and computational register in their current joint state. Then, (i) during the first half-cycle, run the transduction circuit (apply $\hat{\mathcal{D}}$, expose the oscillator to the signal, and apply $\hat{\mathcal{D}}^\dagger$). (ii) during the second half-cycle, apply $2\hat{K}_{\rm Ising}$ in the lab frame. Then, apply a lab-frame SWAP to exchange the CV sensor's state into a new or reset auxiliary oscillator. 

Note that during the second half-cycle the signal continues to act on the CV sensor, but it is not transduced to the qubit. Also note that we apply a SWAP after each Trotter cycle for convenience. Depending on the occupation budget, SWAPs could be deferred and applied only after several cycles. 

In the lab frame, during the $j$th cycle the unitary describing the cycle acting on the auxiliary qubit and computational register is 
\begin{align}
    \hat{V}_j = \exp(-i\hat{K}_{\rm Ising}\delta t) \exp(-i\theta_j\hat{\sigma}_s^z),
    \label{eq:td_trotter_step}
\end{align}
where $\theta_j = 2\alpha\int_{t_j}^{t_j+\delta t/2}du\,B(u)$. The desired evolution is
\begin{align}
    \hat{V}_{j}^{\rm eff} = \mathcal{T}\exp\!\left[
    -i\int_{t_j}^{t_j+\delta t}du \left( \alpha B(u)\hat{\sigma}_s^z + \hat{K}_{\rm Ising} \right)    \right],
    \label{eq:td_effective_unitary}
\end{align}
where $\mathcal{T}$ denotes time ordering. Note that due to Trotterization, the qubit-signal amplitude is halved. We therefore apply the qubit QSS with minimum amplitude $|\alpha| B_{\min}$, which changes the runtime only by a constant factor. 

To bound the Trotterization error, we use the time-dependent product formulas in Ref.~\cite{An2021timedependent}. Writing $\hat{\mathcal{O}}(t) = \alpha B(t)\hat{\sigma}_s^z$, we have 
\begin{align}
    \|\hat{V}_j-\hat{V}_j^{\rm eff}\| \leq \frac{\delta t^2}{4}\left(
    \sup_t\|\dot{\hat{\mathcal{O}}}(t)\| + 2\sup_t \|[\hat{K}_{\rm Ising},\hat{\mathcal{O}}(t)]\|
    \right),
\end{align}
where both suprema are taken over $t_j \leq t \leq t_j+\delta t$. The first term accounts for the signal changing while the transduction and control are alternated. The second term accounts for their non-commutativity. Using $\|\dot{\hat{\mathcal{O}}}(t)\| \leq |\alpha|B\omega_{\max}$ and $\|[\hat{K}_{\rm Ising},\hat{\mathcal{O}}(t)]\| \leq 2|\alpha|B\|\hat{K}_{\rm Ising}\|$, we obtain
\begin{align}
    \|\hat{V}_j-\hat{V}_j^{\rm eff}\| \leq |\alpha|B(\delta t)^2 \left(
    \frac{\omega_{\max}}{4} + \|\hat{K}_{\rm Ising}\|
    \right).
    \label{eq:td_trotter_error}
\end{align}

To run the full qubit QSS algorithm, the cycles are interleaved with single-qubit rotations and repeated. The accumulated error is then bounded by the sum of individual cycle errors. For a protocol of duration $\tau$ that consists of $\tau/\delta t$ cycles, summing Eq.~\eqref{eq:td_trotter_error} and using the fact that $B \leq |\Delta\omega|$ upper bounds the error $\varepsilon$ by 
\begin{align}
    \varepsilon \leq |\alpha|\,|\Delta\omega|\,\tau\delta t \left(
    \frac{\omega_{\max}}{4} + \|\hat{K}_{\rm Ising}\|
    \right). 
    \label{eq:td_total_trotter_error}
\end{align}
To solve $\ACDProb$ we must successfully distinguish the YES and NO instances with probability at least $2/3$. To ensure that the Trotterization does not introduce an error that reduces the success probability below this threshold, we repeat the ideal QSS algorithm a constant number of times so that its success probability exceeds $2/3$ by a fixed margin. Choosing $\delta t \leq T$ so that the total Trotterization error $\varepsilon$ is less than this margin ensures that the subroutine still succeeds with probability at least $2/3$, while leaving the runtime scaling of Eq.~\eqref{eq:qss_d_runtime} unchanged.

\section{Discrete AC Displacement Sensing}\label{sec:discrete}

Thus far, we considered a sensing task where the signal's frequency $\omega$ originates from a continuous frequency band $\Delta\omega$. In this section, we consider the task of detecting signals whose frequencies originate from a finite set, i.e. \emph{discrete AC displacement sensing}. Restricting the frequency in this way gives a simpler setting in which quantum-computing enhanced CV displacement sensing can be demonstrated. 

We note that discrete AC sensing with qubits was considered in Ref.~\cite{chenSensingFrequenciesDiscrete2026} and Ref.~\cite{liuOptimalQuantumSensing2026}. The qubit detection protocols of both references operate without QSP, instead using single-qubit $\pi$ pulses at chosen times to reverse the sign of the signal coupling. Ref.~\cite{liuOptimalQuantumSensing2026} also constructed a protocol for learning discrete-frequency signals with CV sensors using Gaussian sensor and auxiliary oscillator controls, including an analysis of the protocol's occupation, but did not establish general CV sensing-time lower bounds or discuss the impact of a general constraint on the maximum mean occupation. Their Gaussian learning protocol can achieve a sensing time that grows at most as the square root of the number of candidate frequencies, up to logarithmic factors. Our Gaussian-control bound in Theorem~\ref{thm:gaussian} instead applies to uniform detection over a continuous frequency band.

Similarly to $\ACDProb$, we formulate the following decision problem: 
\begin{definition}[$\ACDProbDisc$]
    The discrete AC Displacement Sensing Problem is to distinguish between the YES and NO Hamiltonians of Eq.~\eqref{eq:H_s} with success probability at least $2/3$, and with the guarantees that $B \geq B_{\min}$, $\phi \in [0, 2 \pi)$, and $\omega \in \{\omega_1, \ldots, \omega_{N_f}\}$ with $N_f$ the number of frequencies in the set. 
\end{definition}
The problem differs from $\ACDProb$ only in replacing the continuous frequency interval by a discrete set. Without loss of generality we assume that $0 < \omega_1 < \dots < \omega_{N_f}$, and denote the bandwidth by 
\begin{align}
    |\Delta\omega| = \omega_{N_f} - \omega_1.
    \label{eq:discrete_bandwidth}
\end{align}

\subsection{Discrete GHL-D}\label{sec:discrete_ghld}

For discrete AC displacement sensing we establish the following fundamental lower bound, which is analogous to the continuous-frequency GHL-D:
\begin{theorem}[Discrete Grover-Heisenberg for displacements]
\label{thm:discrete_ghld}
Any protocol that solves $\ACDProbDisc$ while respecting the occupation constraint of Eq.~\eqref{eq:resource} requires
\begin{align}
    \tau = \Omega\!\left( \frac{\sqrt{N_{\rm sep}}}{B_{\min}\kappa} \right),
    \label{eq:discrete_ghld}
\end{align}
where $N_{\rm sep}$ is the largest number of candidate frequencies that can be selected with pairwise separations at least $B_{\min} \kappa$, and $\kappa = \sqrt{n} + \sqrt{n+1}$ with $n$ the occupation budget. 
\end{theorem}

If all candidates are separated by at least $B_{\min} \kappa$, then $N_{\rm sep} = N_f$. Closely spaced candidates therefore simply reduce the number of frequencies that contribute independently to the bound.  The square root scaling with $N_f$ is analogous to the square root scaling with the bandwidth in the continuous-frequency GHL-D. Note that the HL-LF bound of Eq.~\eqref{eq:hl_lf} still holds, requiring only the substitution $\omega_{\min} = \omega_1$. Similarly to the continuous case, it can be stronger than the discrete GHL-D when $\omega_1 \ll B_{\min} \kappa / N_{\rm sep}$.

For equally spaced candidates with spacing $d > 0$, the $k$th frequency is 
\begin{align}
    \omega_k = \omega_1 + (k - 1) d,
    \label{eq:discrete_uniform_grid}
\end{align}
where $k = 1, \ldots, N_f$. Then, the discrete GHL-D can be written as 
\begin{align}
    \tau = \Omega\!\left( \frac{1}{B_{\min} \kappa} \sqrt{\min\!\left\{N_f,\,1 + \frac{|\Delta\omega|}{B_{\min} \kappa}\right\}}
    \right).
    \label{eq:discrete_ghld_uniform}
\end{align}
For a sparse grid with $d \gtrsim B_{\min}\kappa$, the minimum is $\Theta(N_f)$, so we recover the $\sqrt{N_f}$ dependence. Taking the continuum limit $d \to 0$ while increasing $N_f$ to keep the bandwidth fixed makes $N_f$ diverge while the second term remains fixed, recovering the continuous-frequency GHL-D of Eq.~\eqref{eq:GHL_D} up to constant factors. Taking $d \to 0$ while keeping $N_f$ fixed instead gives $|\Delta\omega| = (N_f-1)d \to 0$, so the minimum tends to one and we recover the bandwidth-independent GHL-D scaling of Eq.~\eqref{eq:GHL_D_narrowband}.

\subsection{Proof-of-concept problem}

Next, we consider a proof-of-concept problem that is a restricted instance of $\ACDProbDisc$. Recent superconducting experiments demonstrated Grover-enhanced sensing using a qubit sensor, with an oscillator serving as the computational register~\cite{xu2026,ouellet2026}. Our proof-of-concept protocol reverses these roles, using the oscillator as the sensor and a collective spin as the computational register.

We assume that both the YES-signal amplitude $B$ and the set of $N_f$ candidate frequencies $\{\omega_k\}$ are known. We also assume that the candidate frequencies are equally spaced, with $N_f \geq 2$, $d\gg B\sqrt{N_f}$ and $\omega_1\gg B\sqrt{N_f}$, which we motivate below. We do not assume any knowledge about the signal's phase or about which candidate frequency is present. 

For the computational register we use either a qudit or, as we consider here, the symmetric manifold of $N$ spins-$1/2$ with collective angular momentum $j = N/2$. A convenient basis is the Dicke states, which satisfy $\hat{J}_z \ket{m} = m \ket{m}$, where $m \in \{-j, -j + 1, \ldots, j\}$ and $\hat{J}_z$ is the collective angular momentum operator. We require one Dicke state per candidate frequency, which gives
\begin{align}
    N = N_f - 1. 
    \label{eq:oracle-register-size}
\end{align}
The $k$th candidate frequency $\omega_k$ is therefore associated with the Dicke state $\ket{k-j-1}$. 

The CV sensor is initialized in the vacuum. The collective spin is initialized in a uniform superposition over the Dicke states,
\begin{align}
    \ket{s} = \frac{1}{\sqrt{N_f}} \sum_{m=-j}^j \ket{m}. \label{eq:ket_s}
\end{align} 
We perform Grover's search. If the $k$th frequency is present, the target is the Dicke state $\ket{k-j-1}$. 

Grover's search requires two unitaries: a phase oracle that changes the sign of the target Dicke state, and a diffusion operator~\cite{grover1996}. To realize the phase oracle we employ a dispersive collective spin-oscillator interaction. Including the signal, the desired Hamiltonian during an interrogation is
\begin{align}
    \hat{H}(t) = B(t) \hat{x} + [d (\hat{J}_z + j) + \omega_1 + \delta] \hat{n}, 
    \label{eq:oracle-auxiliary-hamiltonian}
\end{align}
where the second term is a dispersive interaction $d \hat{J}_z \hat{n}$ at strength $d$, plus a known oscillator-only number term at strength $(d j + \omega_1 + \delta)$. When the collective spin is in $\ket{\ell - j - 1}$, the Hamiltonian of Eq.~\eqref{eq:oracle-auxiliary-hamiltonian} is 
\begin{align}
    \hat{H}(t) = B(t) \hat{x} + [d(\ell-1) + \omega_1 + \delta ] \hat{n}. 
\end{align}
The CV sensor's effective frequency is therefore $\omega_\ell + \delta$. Because we start in the uniform superposition $\ket{s}$, for each candidate frequency $\omega_\ell$, there is an effective harmonic oscillator whose frequency is detuned from $\omega_\ell$ by $\delta$.

\subsection{Realizing Grover's algorithm}

We now describe how to use the dispersive interaction to realize the phase oracle and diffusion operator. For a signal at frequency $\omega_k$, the required phase oracle is
\begin{align}
    \hat{O}_k = 1 - 2 \ketbra{k-j-1}{k-j-1}.
    \label{eq:oracle-target}
\end{align}

Eq.~\eqref{eq:oracle-auxiliary-hamiltonian} is diagonal in the Dicke basis. If the collective spin is in the $m$th Dicke state, then the spin and CV sensor evolve as
\begin{align}
    \ket{m} \ket{0} \longmapsto e^{i \Phi_{m}(t)} \ket{m} \ket{\alpha_{m}(t)}.
    \label{eq:oracle-conditional-state}
\end{align}
To realize $\hat{O}_k$, we choose the interrogation duration $t_{\rm int}$ and detuning $\delta$ so that $\Phi_m(t_{\rm int}) \approx \pi \delta_{m,k-j-1}$, and $\alpha_m(t_{\rm int}) \approx 0$ for all $m$. That is, for a signal at the $k$th candidate frequency, we require the $k$th Dicke state to accumulate a relative phase of approximately $\pi$ and the CV sensor to return to the vacuum at time $t_{\rm int}$. 

To satisfy both requirements, we begin by noting that if the signal's frequency is the $k$th in the set, we want to apply a $\pi$ phase to $\ket{k - j - 1}$. The associated oscillator frequency is $\omega_k + \delta$, which is driven by the unknown signal $B(t)$. When $\omega_1 \gg B$ we can make the rotating-wave approximation and neglect the counter-rotating term at $2 \omega_k + \delta$. Then, the oscillator first returns to the vacuum state at time 
\begin{align}
    t_{\rm int} = 2\pi/\delta. \label{eq:oracle-duration}
\end{align}
The geometric phase $\Phi_m(t)$ is determined by the area enclosed in phase space, 
\begin{align}
    \Phi_{k-j-1}(t_{\rm int}) = \frac{B^2}{4 \delta^2} ( \delta t_{\rm int} - \sin(\delta t_{\rm int})) = \frac{B^2 t_{\rm int}}{4\delta}.
\end{align}
Choosing $\delta = B/\sqrt{2}$ results in the desired $\pi$ phase factor applied to $\ket{k-j-1}$. 

We now consider the evolution of the other Dicke states. For any $\ket{\ell - j -1}$ with $\ell \neq k$, the corresponding effective harmonic oscillator frequency differs from the signal's frequency by $\delta + (\ell - k)d$, whose magnitude is at least $d - \delta$. Using our earlier assumption that $d \gg B$, the drive is far off-resonant. Both the residual displacement and the unwanted phase are therefore $O(B / d)$, while the counter-rotating term gives a further correction $O(B / \omega_1)$. Since the evolution is diagonal in the Dicke basis, errors in different Dicke states remain orthogonal. Thus, for any normalized spin superposition state, the state-norm error relative to the ideal unitary $\hat{O}_k$ acting on the same state satisfies
\begin{align}
    \epsilon = O\left( \frac{B}{d} + \frac{B}{\omega_1} \right).  \label{eq:oracle-total-error}
\end{align}

We also require the diffusion operator, 
\begin{align}
    \hat{U}_s = 2 \ketbra{s}{s} - 1,
\end{align}
where $\ket{s}$ is the uniform superposition over all Dicke states of Eq.~\eqref{eq:ket_s}. Global one-axis twisting and global rotations provide universal control over the collective spin~\cite{albertiniControllabilitySymmetricSpin2018}, and variational circuits composed of those two primitives could be used to synthesize $\hat{U}_s$~\cite{bondGlobalVariationalQuantum2025,gutmanUniversalControlSymmetric2023}. We therefore assume that $\hat{U}_s$ can be realized without error. 

For $r$ Grover iterations, the total error is bounded above by $r\epsilon$. We obtain this bound by replacing the ideal oracle calls with imperfect ones, starting with the last call and working backwards. At each replacement, the preceding calls are still ideal, so the oscillator is in the vacuum and the single-call error is at most $\epsilon$. Applying the triangle inequality over the $r$ replacements therefore gives the upper bound $r \epsilon$. Grover search uses $r = O(\sqrt{N_f})$ iterations~\cite{grover1996}, and therefore the accumulated error is small when $d$ and $\omega_1$ are sufficiently large compared to $B \sqrt{N_f}$. 

Finally, we check that the occupation budget is respected throughout the oracle calls. During a Grover phase oracle, the near-resonant drive produces a displacement of magnitude at most $B/\delta = \sqrt{2}$ while the counter-rotating term contributes $O(B/\omega_1)$. After each complete call, the remaining signal-induced displacement is $O(B/d+B/\omega_1)$. Since the intervening spin operations used to realize the diffusion operator preserve oscillator occupation, starting from vacuum and applying the triangle inequality gives
\begin{align}
    \sqrt{\langle\hat{n}(t)\rangle} \leq \sqrt{2} + O\left(\frac{rB}{d}+\frac{rB}{\omega_1}\right)
\end{align}
throughout $r$ calls. Thus, any fixed occupation budget $n>2$ is respected when $d$ and $\omega_1$ are sufficiently large compared with $rB = O(B\sqrt{N_f})$.

To distinguish YES and NO cases, we measure whether the spin is in its initial state $\ket{s}$ after $r$ Grover iterations. Under NO, the phase oracle is the identity and the diffusion operator leaves $\ket{s}$ unchanged. An outcome orthogonal to $\ket{s}$ therefore confirms that a signal is present. Under YES, the oracle and diffusion operator rotate the spin away from $\ket{s}$, giving an ideal detection probability
\begin{align}
    p_{\rm YES} = \sin^2(2r\theta_G),
\end{align}
where $\theta_G = \arcsin(1/\sqrt{N_f})$. For $N_f \geq 2$, choosing $r$ nearest to $\pi/(4\theta_G)$ gives a detection probability of at least $3/4$ using $r = O(\sqrt{N_f})$ iterations. Choosing $r \epsilon \leq 1/12$ thus ensures the success probability is at least $2/3$, with a resulting sensing time $\tau = r t_{\rm int} = O(\sqrt{N_f}/B)$. 

For YES instances with $N_f \geq 3$, Grover search can also identify the signal frequency using a Dicke-basis measurement~\cite{xu2026}. Choosing $r$ nearest to $\pi/(4\theta_G)-1/2$ gives an ideal probability $\sin^2((2r+1)\theta_G)$ of obtaining the marked state $\ket{k-j-1}$ and hence identifying $\omega_k$. The subroutine therefore permits both signal detection and parameter estimation, with an appropriate choice of the number of Grover iterations and a different final measurement.

\section{Conclusion}

In this work we established fundamental limits on the time required to detect AC displacement signals of unknown amplitude, frequency and phase with an occupation-constrained CV sensor. We established the Grover-Heisenberg limit for displacements (GHL-D), which gives a square-root dependence on bandwidth in the broadband regime and applies to protocols with arbitrary auxiliary systems, measurements and feed-forward and feedback operations. We also derived a low-frequency Heisenberg limit (HL-LF) that captures the additional difficulty of detecting slowly varying signals of unknown phase. Together, these bounds describe the fundamental tradeoff between sensor occupation, signal strength, frequency bandwidth and sensing time.

We further showed that unitary Gaussian controls on the sensor and any auxiliary CV modes cannot attain the broadband GHL-D, even with non-Gaussian initial states. We then constructed sensing subroutines that attain the stronger of the general lower bounds up to polylogarithmic factors for $n \gtrsim 1$. This establishes an advantage from coherent non-Gaussian control during signal acquisition beyond that available from probe preparation alone. Finally, we considered discrete candidate frequencies and proposed a proof-of-concept protocol for known-amplitude signals. 

Looking forward, our protocols could be used to detect weak oscillating forces with trapped ions or mechanical resonators. For coherent signals, the broadband speedup could shorten the search for forces of unknown frequency and phase. This could benefit electric-field sensing, and searches for dark matter~\cite{gilmoreQuantumenhancedSensingDisplacements2021}.

\section*{AI Statement}

We used OpenAI's 6 Astra and 6.1 Sol to help perform calculations and edit the manuscript. All content and results were verified by the authors, who take full responsibility for the manuscript.

\section*{Acknowledgments}

L.J.B., H.Z., and A.V.G.~were supported in part by ONR MURI, ARL (W911NF-24-2-0107), NQVL:QSTD:Design:FTL,   NSF STAQ program, NSF RQS (award No.~2553574), AFOSR MURI, DoE ASCR Quantum Testbed Pathfinder program (award No.~DE-SC0024220). L.J.B., H.Z., and A.V.G.~also acknowledge support from the U.S.~Department of Energy, Office of Science, National Quantum Information Science Research Centers, Quantum Systems Accelerator (award No.~DE-SCL0000121) and from the U.S.~Department of Energy, Office of Science, Accelerated Research in Quantum Computing, Fundamental Algorithmic Research toward Quantum Utility (FAR-Qu).
Y.-X.W.~acknowledges support from a QuICS Hartree Postdoctoral Fellowship. 
A.S.N. was supported by the Dutch Research Council (NWO/OCW) as a part of the Quantum Software Consortium (project number 024.003.037), QDNL (project number NGF.1582.22.030).

\bibliography{library}

@article{magnusExponentialSolutionDifferential1954,
  title = {On the exponential solution of differential equations for a linear operator},
  author = {Magnus, Wilhelm},
  year = {1954},
  month = nov,
  journal = {Comm. Pure Appl. Math.},
  volume = {7},
  number = {4},
  pages = {649--673},
  publisher = {Wiley},
  issn = {0010-3640, 1097-0312},
  doi = {10.1002/cpa.3160070404},
  urldate = {2025-07-17},
  copyright = {http://onlinelibrary.wiley.com/termsAndConditions\#vor},
  langid = {english}
}

@article{gilmoreQuantumenhancedSensingDisplacements2021,
  title = {Quantum-enhanced sensing of displacements and electric fields with two-dimensional trapped-ion crystals},
  author = {Gilmore, Kevin A. and Affolter, Matthew and {Lewis-Swan}, Robert J. and Barberena, Diego and Jordan, Elena and Rey, Ana Maria and Bollinger, John J.},
  year = {2021},
  month = aug,
  journal = {Science},
  volume = {373},
  number = {6555},
  pages = {673--678},
  issn = {0036-8075, 1095-9203},
  doi = {10.1126/science.abi5226},
  urldate = {2023-05-17},
  langid = {english},
}

@article{duivenvoordenSingleModeDisplacementSensor2017,
  title = {Single-mode displacement sensor},
  author = {Duivenvoorden, Kasper and Terhal, Barbara M. and Weigand, Daniel},
  journal = {Phys. Rev. A},
  volume = {95},
  issue = {1},
  pages = {012305},
  numpages = {15},
  year = {2017},
  month = {Jan},
  publisher = {American Physical Society},
  doi = {10.1103/PhysRevA.95.012305},
  url = {https://link.aps.org/doi/10.1103/PhysRevA.95.012305}
}

@article{valahuQuantumenhancedMultiparameterSensing2025,
  title = {Quantum-enhanced multiparameter sensing in a single mode},
  author = {Valahu, Christophe H. and Stafford, Matthew P. and Huang, Zixin and Matsos, Vassili G. and Millican, Maverick J. and Chalermpusitarak, Teerawat and Menicucci, Nicolas C. and Combes, Joshua and Baragiola, Ben Q. and Tan, Ting Rei},
  year = 2025,
  month = sep,
  journal = {Sci. Adv.},
  volume = {11},
  number = {39},
  pages = {eadw9757},
  issn = {2375-2548},
  doi = {10.1126/sciadv.adw9757},
  urldate = {2025-10-29},
  langid = {english}
}

@article{wolfMotionalFockStates2019a,
  title = {Motional {Fock} states for quantum-enhanced amplitude and phase measurements with trapped ions},
  author = {Wolf, Fabian and Shi, Chunyan and Heip, Jan C. and Gessner, Manuel and Pezz{\`e}, Luca and Smerzi, Augusto and Schulte, Marius and Hammerer, Klemens and Schmidt, Piet O.},
  year = {2019},
  month = jul,
  journal = {Nat. Commun.},
  volume = {10},
  number = {1},
  pages = {2929},
  issn = {2041-1723},
  doi = {10.1038/s41467-019-10576-4},
  urldate = {2025-05-08},
  langid = {english}
}

@article{hempelEntanglementenhancedDetectionSinglephoton2013,
  title = {Entanglement-enhanced detection of single-photon scattering events},
  author = {Hempel, C. and Lanyon, B. P. and Jurcevic, P. and Gerritsma, R. and Blatt, R. and Roos, C. F.},
  year = {2013},
  month = aug,
  journal = {Nat. Photonics},
  volume = {7},
  number = {8},
  pages = {630--633},
  issn = {1749-4885, 1749-4893},
  doi = {10.1038/nphoton.2013.172},
  urldate = {2025-09-03},
  copyright = {http://www.springer.com/tdm},
  langid = {english}
}

@article{degenQuantumSensing2017,
  title = {Quantum sensing},
  author = {Degen, C. L. and Reinhard, F. and Cappellaro, P.},
  journal = {Rev. Mod. Phys.},
  volume = {89},
  issue = {3},
  pages = {035002},
  numpages = {39},
  year = {2017},
  month = {Jul},
  publisher = {American Physical Society},
  doi = {10.1103/RevModPhys.89.035002},
  url = {https://link.aps.org/doi/10.1103/RevModPhys.89.035002}
}

@article{backesQuantumEnhancedSearch2021,
  title = {A quantum enhanced search for dark matter axions},
  author = {Backes, K. M. and Palken, D. A. and Al Kenany, S. and Brubaker, B. M. and Cahn, S. B. and Droster, A. and Hilton, Gene C. and Ghosh, Sumita and Jackson, H. and Lamoreaux, S. K. and Leder, A. F. and Lehnert, K. W. and Lewis, S. M. and Malnou, M. and Maruyama, R. H. and Rapidis, N. M. and Simanovskaia, M. and Singh, Sukhman and Speller, D. H. and Urdinaran, I. and Vale, Leila R. and {van Assendelft}, E. C. and {van Bibber}, K. and Wang, H.},
  year = 2021,
  month = feb,
  journal = {Nature},
  volume = {590},
  number = {7845},
  pages = {238--242},
  issn = {1476-4687},
  doi = {10.1038/s41586-021-03226-7}
}

@article{zhengQuantumenhancedDarkMatter2025,
  title = {Quantum-enhanced dark matter search using cat states},
  author = {Zheng, Pan and Cai, Yanyan and Xu, Bin and Wen, Shengcheng and Zhang, Libo and Ni, Zhongchu and Mai, Jiasheng and Zeng, Yanjie and Lin, Lin and Hu, Ling and Deng, Xiaowei and Liu, Song and Shu, Jing and Xu, Yuan and Yu, Dapeng},
  journal = {Phys. Rev. Lett.},
  volume = {136},
  issue = {17},
  pages = {171002},
  numpages = {8},
  year = {2026},
  month = {Apr},
  publisher = {American Physical Society},
  doi = {10.1103/wbhn-v1sw},
  url = {https://link.aps.org/doi/10.1103/wbhn-v1sw}
}

@article{braggioQuantumEnhancedSensingAxion2025,
  title = {Quantum-enhanced sensing of axion dark matter with a transmon-based single microwave photon counter},
  author = {Braggio, C. and Balembois, L. and Di Vora, R. and Wang, Z. and Travesedo, J. and Pallegoix, L. and Carugno, G. and Ortolan, A. and Ruoso, G. and Gambardella, U. and D'Agostino, D. and Bertet, P. and Flurin, E.},
  year = {2025},
  month = apr,
  journal = {Phys. Rev. X},
  volume = {15},
  number = {2},
  pages = {021031},
  issn = {2160-3308},
  doi = {10.1103/PhysRevX.15.021031},
  urldate = {2025-09-03},
  langid = {english}
}

@article{dixitSearchingDarkMatter2021,
  title = {Searching for dark matter with a superconducting qubit},
  author = {Dixit, Akash V. and Chakram, Srivatsan and He, Kevin and Agrawal, Ankur and Naik, Ravi K. and Schuster, David I. and Chou, Aaron},
  year = {2021},
  month = apr,
  journal = {Phys. Rev. Lett.},
  volume = {126},
  number = {14},
  pages = {141302},
  issn = {0031-9007, 1079-7114},
  doi = {10.1103/PhysRevLett.126.141302},
  urldate = {2025-09-03},
  langid = {english}
}

@article{grochowskiOptimalPhaseinsensitiveForce2025,
  title = {Optimal phase-insensitive force sensing with non-{Gaussian} states},
  author = {Grochowski, Piotr T. and Filip, Radim},
  journal = {Phys. Rev. Lett.},
  volume = {135},
  issue = {23},
  pages = {230802},
  numpages = {11},
  year = {2025},
  month = {Dec},
  publisher = {American Physical Society},
  doi = {10.1103/7pyw-tgjd},
  url = {https://link.aps.org/doi/10.1103/7pyw-tgjd}
}

@article{gilmoreAmplitudeSensingZeroPoint2017,
  title = {Amplitude sensing below the zero-point fluctuations with a two-dimensional trapped-ion mechanical oscillator},
  author = {Gilmore, K. A. and Bohnet, J. G. and Sawyer, B. C. and Britton, J. W. and Bollinger, J. J.},
  year = 2017,
  month = jun,
  journal = {Phys. Rev. Lett.},
  volume = {118},
  number = {26},
  pages = {263602},
  issn = {0031-9007, 1079-7114},
  doi = {10.1103/PhysRevLett.118.263602},
  urldate = {2023-04-13},
  langid = {english}
}

@article{aasiEnhancedSensitivityLIGO2013,
  title = {Enhanced sensitivity of the {LIGO} gravitational wave detector by using squeezed states of light},
  author = {Aasi, J. and Abadie, J. and Abbott, B. P. and others},
  year = 2013,
  month = aug,
  journal = {Nat. Photonics},
  volume = {7},
  number = {8},
  pages = {613--619},
  issn = {1749-4893},
  doi = {10.1038/nphoton.2013.177}
}

@misc{supp,
  note = {See Supplemental Material.
}
}

@misc{allenQuantumComputingEnhanced2025,
  author = {Allen, Richard R. and Machado, Francisco and Chuang, Isaac L. and Huang, Hsin-Yuan and Choi, Soonwon},
  title = {Quantum computing enhanced sensing}, 
  year = {2025},
  eprint = {2501.07625}, 
  archivePrefix = {arXiv}
}

@inproceedings{grover1996,
  author = {Grover, Lov K.},
  title = {A fast quantum mechanical algorithm for database search},
  booktitle = {Proceedings of the Twenty-Eighth Annual ACM Symposium on Theory of Computing},
  publisher = {ACM}, address = {New York}, pages = {212--219}, year = {1996},
  doi = {10.1145/237814.237866}
}

@misc{xu2026,
  author = {Xu, Yifang and Huang, Hongwei and Zhou, Yilong and Zhu, Yunlai and Ma, Chuanlong and Sun, Lida and Xiao, Lintao and Hua, Ziyue and Wang, Weiting and Chen, Zijie and Cai, Weizhou and Li, Hekang and Wang, Haohua and Wang, Xiaoting and Li, Ming and Zou, Chang-Ling and Sun, Luyan},
  title = {Experimental realization of quantum-computing-enhanced sensing},
  year = {2026}, 
  eprint = {2609.07613}, 
  archivePrefix = {arXiv}
}

@misc{ouellet2026,
  author = {Ouellet, Mathieu and Sen, Purnendu and Wang, Xiangqin and Roy, Saswata and Song, Xingrui and Kremenetski, Vladimir and Prabhu, Sridhar and Fatemi, Valla and McMahon, Peter L.},
  title = {Experimental quantum-computing-enhanced sensing using {Grover}'s algorithm},
  year = {2026}, 
  eprint = {2609.35016}, 
  archivePrefix = {arXiv}
}

@book{Watrous_2018,
  author = {Watrous, John}, title = {The Theory of Quantum Information},
  publisher = {Cambridge University Press}, address = {Cambridge}, year = {2018}
}

@article{bondDisplacement2026,
  author = {Bond, Liam J. and Valahu, Christophe H. and Shankar, Athreya and Tan, Ting Rei and Safavi-Naini, Arghavan},
  title = {Optimal displacement sensing with spin-dependent squeezed states},
  journal = {PRX Quantum},
  volume = {7},
  pages = {020368},
  year = {2026},
  doi = {10.1103/mhvv-pr5d},
  url = {https://doi.org/10.1103/mhvv-pr5d}
}

@misc{pollorenoSimpleBroadbandSignal2026,
  title = {Simple broadband signal detection at the fundamental limit},
  author = {Polloreno, Anthony M. and Smith, Graeme},
  year = 2026,
  month = jul,
  number = {arXiv:2601.19816},
  eprint = {2601.19816},
  archiveprefix = {arXiv},
}

@misc{prabhuQuantumComputationalDisplacement2026,
  title = {Quantum computational displacement sensing},
  author = {Prabhu, Sridhar and Khan, Saeed A. and Song, Xingrui and Ouellet, Mathieu and Yanagimoto, Ryotatsu and Roy, Saswata and Senanian, Alen and Wright, Logan G. and Fatemi, Valla and McMahon, Peter L.},
  year = 2026,
  month = aug,
  number = {arXiv:2604.13177},
  eprint = {2604.13177},
  archiveprefix = {arXiv},
}

@misc{kannanExponentialQuantumAdvantage2026,
  title = {Exponential quantum advantage for learning signals with a single qubit},
  author = {Kannan, Ishaan and Prabhu, Sridhar and Khan, Saeed A. and Sohoni, Mandar M. and Song, Xingrui and Roy, Saswata and Senanian, Alen and Fatemi, Valla and McMahon, Peter L. and Cotler, Jordan},
  year = 2026,
  month = aug,
  number = {arXiv:2608.13521},
  eprint = {2608.13521},
  archiveprefix = {arXiv},
}

@article{wasilewskiQuantumNoiseLimited2010,
  title = {Quantum noise limited and entanglement-assisted magnetometry},
  author = {Wasilewski, W. and Jensen, K. and Krauter, H. and Renema, J. J. and Balabas, M. V. and Polzik, E. S.},
  year = 2010,
  month = mar,
  journal = {Phys. Rev. Lett.},
  volume = {104},
  number = {13},
  pages = {133601},
  issn = {0031-9007, 1079-7114},
  doi = {10.1103/PhysRevLett.104.133601},
  urldate = {2026-11-02},
}

@article{sewellMagneticSensitivityProjection2012,
  title = {Magnetic sensitivity beyond the projection noise limit by spin squeezing},
  author = {Sewell, R. J. and Koschorreck, M. and Napolitano, M. and Dubost, B. and Behbood, N. and Mitchell, M. W.},
  year = 2012,
  month = dec,
  journal = {Phys. Rev. Lett.},
  volume = {109},
  number = {25},
  pages = {253605},
  issn = {0031-9007, 1079-7114},
  doi = {10.1103/PhysRevLett.109.253605},
  urldate = {2026-11-02},
}

@article{faconSensitiveElectrometerBased2016,
  title = {A sensitive electrometer based on a {Rydberg} atom in a {Schr\"odinger}-cat state},
  author = {Facon, Adrien and Dietsche, Eva-Katharina and Grosso, Dorian and Haroche, Serge and Raimond, Jean-Michel and Brune, Michel and Gleyzes, S{\'e}bastien},
  year = 2016,
  month = jul,
  journal = {Nature},
  volume = {535},
  number = {7611},
  pages = {262--265},
  issn = {1476-4687},
  doi = {10.1038/nature18327}
}

@article{masonContinuousForceDisplacement2019,
  title = {Continuous Force and Displacement Measurement below the Standard Quantum Limit},
  author = {Mason, David and Chen, Junxin and Rossi, Massimiliano and Tsaturyan, Yeghishe and Schliesser, Albert},
  year = 2019,
  month = aug,
  journal = {Nat. Phys.},
  volume = {15},
  number = {8},
  pages = {745--749},
  issn = {1745-2481},
  doi = {10.1038/s41567-019-0533-5}
}

@article{krauseHighresolutionMicrochipOptomechanical2012,
  title = {A high-resolution microchip optomechanical accelerometer},
  author = {Krause, Alexander G. and Winger, Martin and Blasius, Tim D. and Lin, Qiang and Painter, Oskar},
  year = 2012,
  month = nov,
  journal = {Nat. Photonics},
  volume = {6},
  number = {11},
  pages = {768--772},
  issn = {1749-4893},
  doi = {10.1038/nphoton.2012.245}
}

@article{bagciOpticalDetectionRadio2014,
  title = {Optical detection of radio waves through a nanomechanical transducer},
  author = {Bagci, T. and Simonsen, A. and Schmid, S. and Villanueva, L. G. and Zeuthen, E. and Appel, J. and Taylor, J. M. and S{\o}rensen, A. and Usami, K. and Schliesser, A. and Polzik, E. S.},
  year = 2014,
  month = mar,
  journal = {Nature},
  volume = {507},
  number = {7490},
  pages = {81--85},
  issn = {1476-4687},
  doi = {10.1038/nature13029}
}

@article{mollerQuantumBackactionevadingMeasurement2017,
  title = {Quantum back-action-evading measurement of motion in a negative mass reference frame},
  author = {M{\o}ller, Christoffer B. and Thomas, Rodrigo A. and Vasilakis, Georgios and Zeuthen, Emil and Tsaturyan, Yeghishe and Balabas, Mikhail and Jensen, Kasper and Schliesser, Albert and Hammerer, Klemens and Polzik, Eugene S.},
  year = 2017,
  month = jul,
  journal = {Nature},
  volume = {547},
  number = {7662},
  pages = {191--195},
  issn = {1476-4687},
  doi = {10.1038/nature22980}
}

@article{An2021timedependent,
  author  = {An, Dong and Fang, Di and Lin, Lin},
  title   = {Time-dependent unbounded {Hamiltonian} simulation with vector norm scaling},
  journal = {Quantum},
  volume  = {5},
  pages   = {459},
  year    = {2021},
  doi     = {10.22331/q-2021-05-26-459}
}

@misc{hoPersistentQuantumEnhancedFrequency2026,
  title = {Persistent quantum-enhanced frequency sensing with {$T^{-3/2}$} scaling},
  author = {Ho, Clayton Z. C. and Wu, Hao and Mitts, Grant D. and Rabinowitz, Joshua A. and Hudson, Eric R.},
  year = 2026,
  month = sep,
  number = {arXiv:2609.22046},
  eprint = {2609.22046},
  archiveprefix = {arXiv}
}

@misc{chenSensingFrequenciesDiscrete2026,
  title = {Sensing frequencies at the discrete {Grover}-{Heisenberg} limit using a single qubit},
  author = {Chen, Boyang and Coladangelo, Andrea and Li, Jerry and Zhang, Haocheng},
  year = 2026,
  month = nov,
  number = {arXiv:2611.15057},
  eprint = {2611.15057},
  archiveprefix = {arXiv}
}

@misc{liuOptimalQuantumSensing2026,
  title = {Optimal quantum sensing algorithms for discrete-frequency spectroscopy},
  author = {Liu, Yu-Jie and Allen, Richard R. and Shen, Ruohan and Ye, Bingtian and Chang, Timothy T. and Choi, Joonhee and Choi, Soonwon},
  year = 2026,
  month = nov,
  number = {arXiv:2611.21560},
  eprint = {2611.21560},
  archiveprefix = {arXiv}
}

@misc{baoQuantumComputingEnhanced2026,
  title = {Quantum computing enhanced search for wavelike dark matter},
  author = {Bao, Yunjia and Cheng, Yu and Jiang, Liang and Wang, Lian-Tao},
  year = 2026,
  month = nov,
  number = {arXiv:2611.14629},
  eprint = {2611.14629},
  archiveprefix = {arXiv}
}

@misc{bogoradGroverAcceleratedSearchDark2026,
  title = {A {Grover}-accelerated search for dark matter},
  author = {Bogorad, Zachary and Harnik, Roni},
  year = 2026,
  month = nov,
  number = {arXiv:2611.14641},
  eprint = {2611.14641},
  archiveprefix = {arXiv}
}

@article{bondGlobalVariationalQuantum2025,
  title = {Global variational quantum circuits for arbitrary symmetric state preparation},
  author = {Bond, Liam J. and Davis, Matthew J. and Min{\'a}{\v r}, Ji{\v r}{\'i} and Gerritsma, Rene and Brennen, Gavin K. and {Safavi-Naini}, Arghavan},
  year = 2025,
  month = jun,
  journal = {Phys. Rev. Res.},
  volume = {7},
  number = {2},
  pages = {L022072},
  issn = {2643-1564},
  doi = {10.1103/PhysRevResearch.7.L022072},
  urldate = {2025-10-10},
  langid = {english}
}

@article{gutmanUniversalControlSymmetric2023,
  title = {Universal control of symmetric states using spin squeezing},
  author = {Gutman, Nir and Gorlach, Alexey and Tziperman, Offek and Ruimy, Ron and Kaminer, Ido},
  journal = {Phys. Rev. Lett.},
  volume = {132},
  issue = {15},
  pages = {153601},
  numpages = {7},
  year = {2024},
  month = {Apr},
  publisher = {American Physical Society},
  doi = {10.1103/PhysRevLett.132.153601},
  url = {https://link.aps.org/doi/10.1103/PhysRevLett.132.153601}
}

@article{albertiniControllabilitySymmetricSpin2018,
  title = {Controllability of symmetric spin networks},
  author = {Albertini, Francesca and D'Alessandro, Domenico},
  year = 2018,
  month = may,
  journal = {J. Math. Phys.},
  volume = {59},
  number = {5},
  pages = {052102},
  issn = {0022-2488, 1089-7658},
  doi = {10.1063/1.5004652},
  urldate = {2024-09-23},
  langid = {english}
}

@article{MontgomeryVaughan1974,
  author = {Montgomery, H. L. and Vaughan, R. C.},
  title = {{Hilbert}'s inequality},
  journal = {J. Lond. Math. Soc.},
  volume = {s2-8},
  number = {1},
  pages = {73-82},
  doi = {10.1112/jlms/s2-8.1.73},
  url = {https://londmathsoc.onlinelibrary.wiley.com/doi/abs/10.1112/jlms/s2-8.1.73},
  year = {1974}
}

@article{Polloreno2023,
  title = {Opportunities and limitations in broadband sensing},
  author = {Polloreno, Anthony M. and Beckey, Jacob L. and Levin, Joshua and Shlosberg, Ariel and Thompson, James K. and Foss-Feig, Michael and Hayes, David and Smith, Graeme},
  journal = {Phys. Rev. Appl.},
  volume = {19},
  issue = {1},
  pages = {014029},
  numpages = {14},
  year = {2023},
  month = {Jan},
  publisher = {American Physical Society},
  doi = {10.1103/PhysRevApplied.19.014029},
  url = {https://link.aps.org/doi/10.1103/PhysRevApplied.19.014029}
}

@article{carneyUltralightDarkMatter2021,
  title = {Ultralight dark matter detection with mechanical quantum sensors},
  author = {Carney, Daniel and Hook, Anson and Liu, Zhen and Taylor, Jacob M and Zhao, Yue},
  year = 2021,
  month = feb,
  journal = {New J. Phys.},
  volume = {23},
  number = {2},
  pages = {023041},
  issn = {1367-2630},
  doi = {10.1088/1367-2630/abd9e7},
  urldate = {2026-11-25}
}

@article{Hume2011,
  title = {Trapped-ion state detection through coherent motion},
  author = {Hume, D. B. and Chou, C. W. and Leibrandt, D. R. and Thorpe, M. J. and Wineland, D. J. and Rosenband, T.},
  journal = {Phys. Rev. Lett.},
  volume = {107},
  issue = {24},
  pages = {243902},
  numpages = {5},
  year = {2011},
  month = {Dec},
  publisher = {American Physical Society},
  doi = {10.1103/PhysRevLett.107.243902},
  url = {https://link.aps.org/doi/10.1103/PhysRevLett.107.243902}
}

@article{Vybornyi2026,
  title = {Line search by quantum logic spectroscopy enhanced with squeezing and statistical tests},
  author = {Vybornyi, Ivan and Chen, Shuying and Spie{\ss{}}, Lukas J. and Schmidt, Piet O. and Hammerer, Klemens},
  journal = {Phys. Rev. A},
  volume = {113},
  issue = {4},
  pages = {042613},
  numpages = {9},
  year = {2026},
  month = {Apr},
  publisher = {American Physical Society},
  doi = {10.1103/gths-s15w},
  url = {https://link.aps.org/doi/10.1103/gths-s15w}
}

@article{songTemporalResolutionLimit2025,
  title = {The temporal resolution limit in quantum sensing},
  author = {Song, Cong-Gang and Cai, Qing-yu},
  year = 2025,
  month = jun,
  journal = {EPJ Quantum Technol.},
  volume = {12},
  number = {1},
  pages = {73},
  issn = {2196-0763},
  doi = {10.1140/epjqt/s40507-025-00377-8}
}

@article{tsangFundamentalQuantumLimits2012,
  title = {Fundamental quantum limits to waveform detection},
  author = {Tsang, Mankei and Nair, Ranjith},
  year = 2012,
  month = oct,
  volume = {86},
  number = {4},
  pages = {042115},
  publisher = {American Physical Society},
  doi = {10.1103/PhysRevA.86.042115},
  journal = {Phys. Rev. A}
}

@article{Park2023quantumrabi,
  title = {Quantum {{Rabi}} interferometry of motion and radiation},
  author = {Park, Kimin and Marek, Petr and Andersen, Ulrik L. and Filip, Radim},
  year = 2023,
  month = may,
  journal = {Quantum},
  volume = {7},
  pages = {1024},
  publisher = {Verein zur F\"orderung des Open Access Publizierens in den Quantenwissenschaften},
  issn = {2521-327X},
  doi = {10.22331/q-2023-05-31-1024}
}

@article{wuWidebandElectricField2025,
  title = {Wideband electric field quantum sensing via motional {{Raman}} transitions},
  author = {Wu, Hao and Mitts, Grant D. and Ho, Clayton Z. C. and Rabinowitz, Joshua A. and Hudson, Eric R.},
  year = 2025,
  month = mar,
  volume = {21},
  number = {3},
  pages = {380--385},
  issn = {1745-2481},
  doi = {10.1038/s41567-024-02753-0},
  journal = {Nat. Phys.}
}

@misc{senQuantumSensorsThat2026,
  title = {Quantum sensors that compute: quantum computational magnetic-field sensing using a superconducting qubit},
  shorttitle = {Quantum Sensors That Compute},
  author = {Sen, Purnendu and Ouellet, Mathieu and Khan, Saeed A. and Wang, Wayne and Prabhu, Sridhar and Senanian, Alen and Banner, William P. and Oliver, William D. and McMahon, Peter L.},
  year = 2026,
  month = aug,
  number = {arXiv:2608.17400},
  eprint = {2608.17400},
  archiveprefix = {arXiv},
}

@article{malnouSqueezedVacuumUsed2019,
  title = {Squeezed vacuum used to accelerate the search for a weak classical signal},
  author = {Malnou, M. and Palken, D. A. and Brubaker, B. M. and Vale, Leila R. and Hilton, Gene C. and Lehnert, K. W.},
  year = 2019,
  month = may,
  volume = {9},
  number = {2},
  pages = {021023},
  publisher = {American Physical Society},
  doi = {10.1103/PhysRevX.9.021023},
  journal = {Phys. Rev. X}
}

@article{giovannettiQuantumenhancedMeasurementsBeating2004,
  title = {Quantum-enhanced measurements: {{beating}} the standard quantum limit},
  author = {Giovannetti, Vittorio and Lloyd, Seth and Maccone, Lorenzo},
  year = 2004,
  journal = {Science},
  volume = {306},
  number = {5700},
  pages = {1330--1336},
  doi = {10.1126/science.1104149}
}

@article{martynGrandUnificationQuantum2021,
  title = {Grand unification of quantum algorithms},
  author = {Martyn, John M. and Rossi, Zane M. and Tan, Andrew K. and Chuang, Isaac L.},
  year = 2021,
  month = dec,
  journal = {PRX Quantum},
  volume = {2},
  number = {4},
  pages = {040203},
  publisher = {American Physical Society},
  doi = {10.1103/PRXQuantum.2.040203}
}

@article{marciniakOptimalMetrologyProgrammable2022,
  title = {Optimal metrology with programmable quantum sensors},
  author = {Marciniak, Christian D. and Feldker, Thomas and Pogorelov, Ivan and Kaubruegger, Raphael and Vasilyev, Denis V. and van Bijnen, Rick and Schindler, Philipp and Zoller, Peter and Blatt, Rainer and Monz, Thomas},
  year = 2022,
  month = mar,
  journal = {Nature},
  volume = {603},
  number = {7902},
  pages = {604--609},
  issn = {0028-0836, 1476-4687},
  doi = {10.1038/s41586-022-04435-4},
  urldate = {2024-09-23},
  langid = {english}
}

@article{ganapathyBroadbandQuantumEnhancement2023,
  title = {Broadband quantum enhancement of the {{LIGO}} detectors with frequency-dependent squeezing},
  author = {Ganapathy, D. and Jia, W. and Nakano, M. and others},
  year = 2023,
  month = oct,
  volume = {13},
  number = {4},
  pages = {041021},
  publisher = {American Physical Society},
  doi = {10.1103/PhysRevX.13.041021},
  collaboration = {LIGO O4 Detector Collaboration},
  journal = {Phys. Rev. X}
}

@article{aharonovMeasuringEnergyEstimating2002,
  title = {Measuring Energy, Estimating {{Hamiltonians}}, and the Time-Energy Uncertainty Relation},
  author = {Aharonov, Y. and Massar, S. and Popescu, S.},
  year = 2002,
  month = nov,
  journal = {Phys. Rev. A},
  volume = {66},
  number = {5},
  pages = {052107},
  publisher = {American Physical Society},
  doi = {10.1103/PhysRevA.66.052107}
}

% %%%%% SUPPLEMENTAL MATERIAL %%%%%

% Include supplemental sections in the table of contents.
\let\addcontentsline\savedaddcontentsline

\clearpage
\newpage
\mbox{~}

\setcounter{section}{0}
\setcounter{equation}{0}
\setcounter{figure}{0}
\setcounter{table}{0}
\setcounter{page}{1}

\renewcommand{\thefigure}{\arabic{figure}}

\let\thesectionWithoutS\thesection 
\renewcommand{\thesection}{S\thesectionWithoutS}

\let\theequationWithoutS\theequation 
\renewcommand{\theequation}{S\theequationWithoutS}
\let\thefigureWithoutS\thefigure 
\renewcommand{\thefigure}{S\thefigureWithoutS}

\title{Supplemental Material: \mytitle}

\maketitle
\onecolumngrid
\tableofcontents

\section{Lower bounds on solving the AC Displacement Sensing Problem}

\subsection{Proof of the Grover-Heisenberg Limit for Displacements}\label{app:universal}

In this section we establish the Grover-Heisenberg limit for displacements that is introduced in Sec.~\ref{sec:bounds} of the main text. Similarly to Ref.~\cite{allenQuantumComputingEnhanced2025}, we bound the frequency-averaged distinguishability over short-time segments, and then sum the responses to obtain a bound that applies to protocols of any duration. When bounding the short-time response we cannot directly apply the bounded-operator Dyson series strategy of Ref.~\cite{allenQuantumComputingEnhanced2025}. This is because Eq.~\eqref{eq:resource} bounds $\| \hat{x} \ket{\Phi(t)} \|$, but does not bound the operator norm of $\hat{x}$ or higher-order moments. Instead, we use integration by parts and Fourier transform identities.

As noted after Eq.~\eqref{eq:H}, it suffices to consider pure states. In the interaction picture with respect to the control Hamiltonian $\hat{K}$, we denote the NO case state $\ket{\psi}$ which is time independent in the interaction picture, the YES case state $\ket{\psi_\omega(t)}$, and the signal generator $\hat{x}(t)$. The overlap between the YES and NO states is denoted
\begin{align}
    c_\omega(t) = \braket{\psi}{\psi_\omega(t)}. 
\end{align}
The NO-case occupation bound ensures that $c_\omega(t)$ is absolutely continuous. By the Holevo-Helstrom theorem~\cite{Watrous_2018}, distinguishing the YES and NO states at the end of the protocol with success probability at least $2/3$ requires $|c_\omega(\tau)| \leq \sqrt{8/9}$. Since $c_\omega(0)=1$, this implies that
\begin{align}
    \delta \leq |1-c_\omega(\tau)| = \left|\int_0^\tau dt\,\dot{c}_\omega(t)\right|,
    \label{eq:cdot_omega}
\end{align}
where $\delta = 1-\sqrt{8/9}$. Our proof strategy is to upper bound the right-hand side of Eq.~\eqref{eq:cdot_omega} as a function of $\tau$. This establishes the maximum change in the joint state of the sensor and auxiliary system. This implies a lower bound, via the Holevo-Helstrom theorem and Eq.~\eqref{eq:cdot_omega}, on the duration that is required before the joint states can be distinguished with the required probability.

\subsubsection{Frequency-integrated bound} 

We begin by fixing $B = B_{\min}$ and the phase $\phi$. Any protocol solving $\ACDProb$ must succeed for such signals. As such, a lower bound on their detection time also applies to the full problem. We assume that $B_{\min} \leq |\Delta\omega|$. Consequently, the considered YES signals satisfy the occupation constraint of Eq.~\eqref{eq:resource}.  We divide the protocol into $q = \lceil\tau/T\rceil$ segments, each of duration at most $T \leq (B \kappa)^{-1}$. Writing $t_j = \min\{jT,\tau\}$, the triangle inequality gives
\begin{align}
 |1-c_\omega(\tau)| = \left|\sum_{j=0}^{q-1}\Delta c_{\omega,j}\right| \leq \sum_{j=0}^{q-1}|\Delta c_{\omega,j}|, \label{eq:telescoping}
\end{align}
where $\Delta c_{\omega,j} = c_\omega(t_{j+1}) - c_\omega(t_j)$. Bounding the signal's response over each of the short segments in Eq.~\eqref{eq:telescoping} and then summing their contributions yields a lower bound that is tighter than would otherwise be obtained from bounding the response over the entire protocol duration.

The same bound applies to any segment, so we drop the $j$ index. We denote the segment's initial time by $s_i$, the final time by $s_f$, and the duration $s_f - s_i \leq T$. We introduce an auxiliary (unnormalized) state vector
\begin{align}
 \ket{A_\omega(u)} = \int_{s_i}^u dv\,\cos(\omega v+\phi)\hat{x}(v)\ket{\psi}.
 \label{eq:ghld_auxiliary_vector}
\end{align}
The occupation budget ensures that both $\ket{A_\omega(t)}$ and $\ket{\psi_\omega(t)}$ are absolutely continuous. We can write the overlap derivative appearing in Eq.~\eqref{eq:telescoping} as a time derivative of $\ket{A_\omega(u)}$, 
\begin{align}
    \dot{c}_\omega(t) = -i B \langle \dot{A}_\omega(t) | \psi_\omega(t) \rangle.
\end{align}
Integrating by parts from $t=s_i$ to $t=s_f$ then yields
\begin{align}
 \ \int_{s_i}^{s_f}dt\,\dot{c}_\omega(t) = -i B\braket{A_\omega(s_f)}{\psi_\omega(s_f)} + i B\int_{s_i}^{s_f}\!dt\,\langle A_\omega(t) | \dot{\psi}_\omega(t) \rangle,
\end{align}
where we used the fact that $A_\omega(s_i) = 0$. We emphasize that both terms can be bounded without controlling the operator norm of $\hat{x}(t)$. Taking the absolute value and using the fact that $\|\psi_\omega(t)\| = 1$ and $\|\dot{\psi}_\omega(t)\| \leq B\kappa$, with the latter following from the YES-case resource constraint and Eq.~\eqref{eq:kappa}, we obtain
\begin{align}
 |\Delta c_\omega| \leq B\|A_\omega(s_f)\| + B^2\kappa\int_{s_i}^{s_f}\!dt\,\|A_\omega(t)\|.
 \label{eq:dotc_omega_leq}
\end{align}
To solve $\ACDProb$ a protocol must succeed at any frequency in the frequency interval. We therefore integrate Eq.~\eqref{eq:dotc_omega_leq} over the frequency interval. Using the NO-case bound $\|\hat{x}(v)\ket{\psi}\| \leq \kappa$, Plancherel's identity gives
\begin{align}
 \int_{\mathbb{R}}d\omega\,\|A_\omega(u)\|^2 = \pi\int_{s_i}^{u}dv\,\|\hat{x}(v)\ket{\psi}\|^2 \leq \pi\kappa^2(u-s_i).
\end{align}
Applying the Cauchy-Schwarz inequality over the frequency interval $\Delta\omega$ then gives
\begin{align}
 \int_{\Delta\omega}d\omega\,\|A_\omega(u)\| \leq \kappa\sqrt{\pi|\Delta\omega|(u-s_i)}. \label{eq:plancherel_cauchy}
\end{align}
Therefore, integrating Eq.~\eqref{eq:dotc_omega_leq} over the frequency interval $\Delta\omega$ and applying the preceding inequality gives
\begin{align}\begin{split}
  \int_{\Delta\omega}d\omega\,|\Delta c_\omega| &\leq B\kappa\sqrt{\pi|\Delta\omega|(s_f-s_i)} + B^2\kappa^2\sqrt{\pi|\Delta\omega|}\int_{s_i}^{s_f}dt\,\sqrt{t-s_i} \\ 
 &\leq B\kappa\sqrt{\pi|\Delta\omega|T} \left(1+\frac{2}{3}B\kappa T\right) = \frac{5}{3}\sqrt{\pi B\kappa|\Delta\omega|},
 \label{eq:short_time_bound}
\end{split}\end{align}
where we used the integral $\int_0^Tdu\,\sqrt{u} = 2T^{3/2}/3$, and the inequality $s_f - s_i \leq T = (B\kappa)^{-1}$. We see that short segments are useful because the second integral grows as $T^{3/2}$ for large $T$. 

We now sum the segment contributions. Combining Eqs.~\eqref{eq:cdot_omega},~\eqref{eq:telescoping}, and~\eqref{eq:short_time_bound} yields
\begin{align}
 \delta|\Delta\omega| &\leq \int_{\Delta\omega}d\omega\,|1-c_\omega(\tau)| \leq \sum_{j=0}^{q-1} \int_{\Delta\omega}d\omega\,|\Delta c_{\omega,j}| \leq \frac{5}{3}q\sqrt{\pi B\kappa|\Delta\omega|}.
\end{align}
Since $\delta$ must be a fixed constant, the number of segments must be
\begin{align}
    q = \Omega\left(\sqrt{\frac{|\Delta\omega|}{B\kappa}}\right). 
\end{align}
Every segment has duration $T = (B\kappa)^{-1}$, except for the last segment which may be shorter. The total protocol duration is therefore lower bounded by $\tau \geq (q-1)T$. When $|\Delta\omega|/(B \kappa)$ exceeds a sufficiently large constant, at least two segments are required, which implies that $q-1 \geq q/2$. This means that $\tau \geq qT/2$, giving the lower bound on the protocol duration to be
\begin{align}
 \tau = \Omega(|\Delta\omega|^{1/2} (B\kappa)^{-3/2}). \label{eq:tau_broadband}
\end{align}

\subsubsection{Pointwise bound} 

We now fix any allowed amplitude $B \geq B_{\min}$ and derive a pointwise bound using only the NO-case occupation constraint. This bound applies at every bandwidth. For $B = B_{\min}$, it gives the GHL-D scaling in the narrowband regime $|\Delta\omega| \leq B_{\min}\kappa$.

Because the protocol must succeed at every allowed frequency, successfully distinguishing between YES and NO at a single frequency also gives a lower bound on the protocol duration. From the interaction-picture Schr\"{o}dinger equation, directly taking the derivative of the definition of $c_\omega(t)$ yields
\begin{align}
 \dot{c}_\omega(t) = -iB\cos(\omega t+\phi) \braket{\psi}{\hat{x}(t)|\psi_\omega(t)}.
\end{align}
Applying the NO-case occupation constraint and Eq.~\eqref{eq:kappa} yields
\begin{align}
 |\dot{c}_\omega(t)| \leq B\|\hat{x}(t)\ket{\psi}\| \leq B\kappa.
\end{align}
Integrating over time and applying Eq.~\eqref{eq:cdot_omega} gives
\begin{align}
 \delta \leq \left|\int_0^\tau dt\,\dot{c}_\omega(t)\right| 
 \leq \int_0^\tau dt\,|\dot{c}_\omega(t)|
 \leq B\kappa\tau. \label{eq:tau_narrowband}
\end{align}
Successfully distinguishing between YES and NO therefore requires
\begin{align}
    \tau = \Omega( B^{-1} \kappa^{-1}).
\end{align}

\subsubsection{Combining the bounds}

Any protocol solving $\ACDProb$ must succeed at $B = B_{\min}$. At this amplitude, Eq.~\eqref{eq:tau_narrowband} gives $\tau = \Omega(B_{\min}^{-1}\kappa^{-1})$ at every bandwidth. Eq.~\eqref{eq:tau_broadband} provides a stronger bound when $|\Delta\omega| \gtrsim B_{\min} \kappa$. Together, they give Eq.~\eqref{eq:GHL_D} up to constant factors, establishing the GHL-D.

\subsection{Proof of the Low-frequency Heisenberg Limit}\label{app:hl_lf}

In this section we establish Theorem~\ref{thm:hl_lf}. We fix $B = B_{\min}$, $\omega = \omega_{\min}$, and $\phi = \pi/2$. For this problem instance, the signal vanishes initially and has magnitude $B_{\min}|\sin(\omega_{\min}t)| \leq B_{\min}\omega_{\min}t$.

We use the interaction-picture states $\ket{\psi}$, $\ket{\psi_\omega(t)}$, and overlap $c_\omega(t)$ of Sec.~\ref{app:universal}. Retaining the signal's time dependence in the pointwise overlap bound gives
\begin{align}
 |\dot{c}_{\omega}(t)| \leq B|\sin(\omega t)|\,\|\hat{x}(t)\ket{\psi}\| \leq B\kappa\omega t.
\end{align}
Successfully distinguishing YES and NO with probability at least $2/3$ requires Eq.~\eqref{eq:cdot_omega}, with $\delta=1-\sqrt{8/9}$. Integrating the overlap bound over the full protocol duration yields
\begin{align}
 \delta \leq |1-c_{\omega}(\tau)| \leq \int_0^\tau dt \, | \dot{c}_{\omega}(t) | \leq \frac{1}{2} B \kappa \omega \tau^2.
\end{align}
Rearranging gives
\begin{align}
 \tau = \Omega\!\left(\frac{1}{\sqrt{B_{\min}\kappa\omega_{\min}}}\right),
\end{align}
which establishes Theorem~\ref{thm:hl_lf}.

\section{Restricted sensing models}

\subsection{Proof for Gaussian sensing controls}
\label{app:quadratic}\label{sec:quadratic}

In this subsection we establish Theorem~\ref{thm:gaussian}. We consider a single coherent sensing interval with arbitrary initial joint probe and final joint measurement. During signal acquisition, the sensor and any finite number of auxiliary CV modes evolve unitarily under signal-independent Gaussian controls. 

We denote the sensor and auxiliary quadratures by $\hat{\boldsymbol{R}} = (\hat{x}, \hat{p}, \hat{x}_1, \hat{p}_1, \ldots)^T$, with $[\hat{R}_j,\hat{R}_k] = 2iJ_{jk}$. Any control Hamiltonian that is at most quadratic in quadrature operators can be written as
\begin{align}
 \hat{K}_{\rm quad}(t) = \frac{1}{4}\hat{\boldsymbol{R}}^{T}G(t)\hat{\boldsymbol{R}}
  + \boldsymbol{h}(t)^T\hat{\boldsymbol{R}} + k_0(t),
 \label{eq:quadratic_controls}
\end{align}
where $G(t)$ is a real symmetric matrix, $\boldsymbol{h}(t)$ is a real vector, and $k_0(t)$ is real. All coefficients are independent of the signal. 

Because the control Hamiltonian is at most quadratic in quadrature operators, the quadratures evolve under the control-only propagator according to the Heisenberg equations of motion,
\begin{align}
 \frac{d\hat{\boldsymbol{R}}(t)}{dt} = JG(t)\hat{\boldsymbol{R}}(t)+2J\boldsymbol{h}(t),
 \qquad
 J = \begin{pmatrix} 
 0 & 1 \\ -1 & 0 
 \end{pmatrix}
 \oplus
 \begin{pmatrix} 
 0 & 1 \\ -1 & 0 
 \end{pmatrix}
 \oplus
 \cdots,
\end{align}
where $J$ is the standard symplectic form. Under Gaussian control, each evolved quadrature is therefore a linear combination of the initial quadratures, plus a scalar offset. The unequal-time commutator $[\hat{x}(t),\hat{x}(t')]$ is then a $c$-number for any $t,t'$, so the Magnus expansion terminates at second order~\cite{magnusExponentialSolutionDifferential1954}. Using the Magnus expansion, the YES propagator is
\begin{align}
 \hat{U}_\omega(\tau) &= \exp[i\theta_\omega]\exp[-iB\hat{A}_\omega],
 \label{eq:quadratic_propagator}
\end{align}
where $\theta_\omega$ contributes only a global phase and therefore does not affect the distinguishability of the YES and NO states. We also introduced the integrated operator
\begin{align}
 \hat{A}_\omega &= \int_0^\tau dt\,\cos(\omega t+\phi)\hat{x}(t),
 \label{eq:quadratic_integrated_generator}
\end{align}
with the notation following the auxiliary vector of Eq.~\eqref{eq:ghld_auxiliary_vector} from the GHL-D proof. 

Using the same notation as in Sec.~\ref{app:universal}, in the interaction picture with respect to $\hat{K}_{\rm quad}$, we denote the joint NO state by $\ket{\psi}$ and the joint YES state by $\ket{\psi_\omega(t)}$. From the exact propagator in Eq.~\eqref{eq:quadratic_propagator} their overlap is
\begin{align}
 c_\omega(\tau) = e^{i\theta_\omega} \bra{\psi} e^{-iB\hat{A}_\omega}\ket{\psi}.
 \label{eq:quadratic_purified_overlap}
\end{align}
Since the global phase does not affect $|c_\omega(\tau)|$, we can write the absolute value of Eq.~\eqref{eq:quadratic_purified_overlap} as 
\begin{align}
 |c_\omega(\tau)| = \left| 1 - \bra{\psi}(1-e^{-iB\hat{A}_\omega})\ket{\psi} \right|.
\end{align}
The triangle inequality followed by Cauchy-Schwarz then gives
\begin{align}
 |c_\omega(\tau)| \geq 1 - \|(1 - e^{-iB\hat{A}_\omega})\ket{\psi}\| \geq 1 - B\|A_\omega(\tau)\|.
 \label{eq:quadratic_overlap_bound}
\end{align}
The last inequality follows from the inequality $|1 - e^{-iz}| \leq |z|$, which we can apply to $B \hat{A}_\omega$ because $\|\hat{A}_\omega\ket{\psi}\| = \|A_\omega(\tau)\| \leq \kappa \tau$ is finite. 

Next, from the Holevo-Helstrom theorem, successfully distinguishing the YES and NO cases requires
\begin{align}
 \delta \leq 1 - |c_\omega(\tau)| \leq B\|A_\omega(\tau)\|,
 \label{eq:quadratic_response}
\end{align}
for a constant $\delta = 1-\sqrt{8/9}$, as in Sec.~\ref{app:universal}. Fixing $B = B_{\min}$ and the phase $\phi$, we can rewrite the inequality of Eq.~\eqref{eq:plancherel_cauchy} with $s_i = 0$ and $u = \tau$ as 
\begin{align}
 \int_{\Delta\omega}d\omega\,\|A_\omega(\tau)\| \leq \kappa\sqrt{\pi|\Delta\omega|\tau}.
 \label{eq:quadratic_integrated_response}
\end{align}
Integrating Eq.~\eqref{eq:quadratic_response} over the frequency interval and applying the preceding inequality therefore yields
\begin{align}
 \delta|\Delta\omega| &\leq \int_{\Delta\omega}d\omega\,[1-|c_\omega(\tau)|] \leq B_{\min}\int_{\Delta\omega}d\omega\,\|A_\omega(\tau)\| \leq B_{\min}\kappa\sqrt{\pi|\Delta\omega|\tau}.
 \label{eq:quadratic_bandwidth}
\end{align}
Rearranging gives
\begin{align}
 \tau = \Omega\!\left(\frac{|\Delta\omega|}{B_{\min}^2\kappa^2}\right),
\end{align}
which establishes Eq.~\eqref{eq:gaussian_control_time}. 

Above, we considered a single coherent sensing interval. To extend it to a sequence of independent sensing intervals, let $T_j$ be the duration of interval $j$, $c_{\omega,j}$ the final overlap between the YES and NO instance states, and $\ket{A_{\omega,j}}$ its auxiliary vector. The exact propagator gives $1 - |c_{\omega,j}|^2 \leq B_{\min}^2\|A_{\omega,j}\|^2$. After removing the scalar phase, $\hat{V}_{\omega,j} = \exp(-i B_{\min} \hat{A}_{\omega,j})$ satisfies $1 - |c_{\omega,j}|^2 \leq \| (\hat{V}_{\omega,j} - 1) \ket{\psi_j} \|^2 \leq B_{\min}^2 \| A_{\omega,j} \|^2$, where $\ket{\psi_j}$ is the initial state of interval $j$. Because each interrogation is independent, the joint purified overlap is $\prod_j c_{\omega,j}$. Successful discrimination therefore requires $1-\prod_j|c_{\omega,j}|^2 \geq 1/9$. Using $1-\prod_j|c_{\omega,j}|^2 \leq \sum_j(1-|c_{\omega,j}|^2)$, integrating over frequency, and applying Plancherel's identity to each interrogation gives
\begin{align}
 \frac{|\Delta\omega|}{9} \leq B_{\min}^2\sum_j\int_{\Delta\omega}d\omega\,\|A_{\omega,j}\|^2 \leq \pi B_{\min}^2\kappa^2\sum_jT_j \leq \pi B_{\min}^2\kappa^2\tau.
\end{align}
Thus, $\tau = \Omega(|\Delta\omega|/(B_{\min}^2\kappa^2))$, which still scales linearly with the bandwidth.

\subsection{Sequential displacement searches}
\label{app:sequential_search}\label{sec:sm:restricted}\label{sec:sm:sequential_search}\label{sec:sequential_search}

In this subsection we establish Theorem~\ref{thm:sequential}. We consider protocols that operate by dividing the frequency interval $\Delta\omega$ into $M$ contiguous bins that are each tested sequentially. Each bin contains a trial frequency $\omega_j$, and is tested by preparing an arbitrary probe state, performing one uninterrupted interrogation of duration $T_j$ at frequency $\omega_j$, and measuring. Each test must be able to distinguish NO from any YES signal that is within its bin boundaries, with probability at least $2/3$. For each bin the trial frequency, start time, duration, probe state and measurement are fixed. 

Setting $B = B_{\min}$, applying the pointwise bound of Eq.~\eqref{eq:tau_narrowband} gives
\begin{align}
 T_j \geq \frac{\delta}{B_{\min}\kappa}.
 \label{eq:seq_single_bound}
\end{align}

Next, we bound the width of a bin that can be tested with one interrogation. We tune the oscillator to the trial frequency $\omega_j$ and let it evolve freely during the interrogation. This corresponds to the control Hamiltonian $\hat{K} = \omega_j \hat{n}$. For a given trial, denote the start and end times by $s_i$ and $s_f$, and the duration by $T = s_f - s_i$. In the interaction picture with respect to $\hat{K}$, the signal generator is 
\begin{align}
 \hat{x}(t) = \hat{x} \cos[\omega_j(t-s_i)] + \hat{p} \sin[\omega_j(t-s_i)].
\end{align}
In this interaction picture, the signal produces a displacement with amplitude
\begin{align}
 \gamma_j(\omega,\phi) = -iB\int_{s_i}^{s_f}dt\,e^{i\omega_j(t-s_i)}\cos(\omega t+\phi),
 \label{eq:seq_beta_exact}
\end{align}
where $\omega$ and $\phi$ are the unknown signal frequency and phase. Expanding the cosine gives two contributions oscillating at $\omega_j - \omega$ and $\omega_j + \omega$. 

At each bin, the test must detect every allowed YES signal whose frequency lies within its width. We bound the bin width by showing that sufficiently far from the trial frequency, the displacement is too small to distinguish YES from NO with probability at least $2/3$. For $B = B_{\min}$ and $\omega \neq \omega_j$, expanding the cosine and applying the triangle inequality, we bound the magnitude of $\gamma_j(\omega,\phi)$ as 
\begin{align}
 |\gamma_j(\omega,\phi)| \leq \frac{B_{\min}}{2} \left[ \left|\int_{s_i}^{s_f}dt\,e^{i(\omega_j+\omega)t}\right| + \left|\int_{s_i}^{s_f}dt\,e^{i(\omega_j-\omega)t}\right| \right].
\end{align}
Each integral is bounded by 
\begin{align}
 \left|\int_{s_i}^{s_f}dt\,e^{i(\omega_j\pm\omega)t}\right| = \frac{\left|e^{i(\omega_j\pm\omega)s_f}-e^{i(\omega_j\pm\omega)s_i}\right|}{|\omega_j\pm\omega|} \leq \frac{2}{|\omega_j\pm\omega|}, \qquad \omega \neq \omega_j.
\end{align}
Thus, 
\begin{align}
 |\gamma_j(\omega,\phi)| \leq B_{\min}\left( \frac{1}{|\omega-\omega_j|} + \frac{1}{\omega+\omega_j} \right) \leq \frac{2B_{\min}}{|\omega-\omega_j|},
\end{align}
where we used the inequality $\omega_j + \omega \geq |\omega_j - \omega|$ which holds because both frequencies are positive. Next, for an interrogation from $s_i$ to $s_f$, the integrated signal generator introduced in Eq.~\eqref{eq:quadratic_integrated_generator} satisfies
\begin{align}
 B_{\min}\hat{A}_\omega = B_{\min}\int_{s_i}^{s_f}dt\,\cos(\omega t+\phi)\hat{x}(t) = i(\gamma_j\hat{a}^\dagger-\gamma_j^*\hat{a}),
\end{align}
where the last equality is obtained using Eq.~\eqref{eq:seq_beta_exact} at $B = B_{\min}$. For the prepared probe state $\ket{\psi}$, the occupation constraint and the triangle inequality give
\begin{align}
    B_{\min} \|\hat{A}_\omega\ket{\psi}\| \leq |\gamma_j| \left( \|\hat{a}^\dagger\ket{\psi}\| + \|\hat{a}\ket{\psi}\| \right) \leq \kappa|\gamma_j|.
\end{align}
Applying the overlap argument of Eq.~\eqref{eq:quadratic_response} to this interrogation, successfully distinguishing YES from NO with probability at least $2/3$ requires $\delta \leq  B_{\min}\|\hat{A}_\omega\ket{\psi}\|$. Combining this requirement with the bounds above gives
\begin{align}
 \delta \leq B_{\min}\|\hat{A}_\omega\ket{\psi}\| \leq \kappa|\gamma_j| \leq \frac{2B_{\min}\kappa}{|\omega-\omega_j|}.
\end{align}
Consequently, every frequency assigned to the bin must satisfy $|\omega-\omega_j| \leq 2B_{\min}\kappa/\delta$, and so each bin has width at most $4B_{\min}\kappa/\delta$.

The bins must cover the full frequency interval, which requires the number of bins to be at least 
\begin{align}
 M \geq \frac{|\Delta\omega|\delta}{4 B_{\min} \kappa}.
 \label{eq:seq_bin_count}
\end{align}
Combining this with the minimum duration of each test in Eq.~\eqref{eq:seq_single_bound}, performing the tests sequentially requires
\begin{align}
 \tau \geq \sum_{j=1}^M T_j \geq \frac{M\delta}{B_{\min}\kappa} \geq \frac{\delta^2|\Delta\omega|}{4B_{\min}^2\kappa^2}.
 \label{eq:seq_band_bound}
\end{align}

At least one bin must be tested, so Eq.~\eqref{eq:seq_single_bound} also gives $\tau \geq \delta/(B_{\min}\kappa)$. Combining these bounds yields
\begin{align}
 \tau = \Omega\!\left(\frac{1}{B_{\min}\kappa}\left\lceil\frac{|\Delta\omega|}{B_{\min}\kappa}\right\rceil\right),
 \label{eq:sm:sequential_HL}
\end{align}
including when the interrogation durations differ between bins. This establishes Theorem~\ref{thm:sequential}.

\section{Explicit subroutine constructions}

In this section we provide the sensing subroutine constructions that were discussed in Sec.~\ref{sec:protocols} of the main text. Each subroutine detects YES signals in a specific region of signal parameter space.

\subsection{Subroutine for the low-frequency regime}\label{app:sensing_composition}

Here, we give the low-frequency subroutine that detects YES signals with amplitudes $B \geq B_{\min}$ and frequencies $\omega \leq B_{\min} \sqrt{n}$. We assume $n \geq 1$. The subroutine consists of three steps: 

\begin{enumerate}
\item Initialization: The CV sensor starts in the vacuum and the auxiliary qubit in $\ket{+}$. We apply the transduction circuit's conditional displacement with $\alpha = \lambda \sqrt{n}/2$, where $\lambda \in [0,1]$ determines the transduction strength.  
\item Acquisition: Signal acquisition begins at time $t=0$ and has duration $t_{\rm int}$. In the SDF dressed frame, the qubit's evolution is described by the Hamiltonian
\begin{align}
 \hat{H}_{\rm q}(t) = B \lambda \sqrt{n} \cos(\omega t+\phi)\hat{\sigma}_s^z,
 \label{eq:composition_qubit_signal}
\end{align}
\item Post-acquisition: We undo the conditional displacement, transfer the sensor's remaining motion to a vacuum auxiliary oscillator, and measure $\hat{\sigma}_x$. For NO signals the qubit remains in $\ket{+}$, and therefore if the measurement returns $\ket{+}$ we declare NO. If the measurement returns $\ket{-}$, we declare YES. The probability of obtaining $\ket{-}$ is
\begin{align}
 p_-(t_{\rm int},\lambda) = \sin^2\!\left[\lambda a\bigl(\sin[\omega t_{\rm int}+\phi] - \sin\phi\bigr)\right].
 \label{eq:composition_low_click}
\end{align}
where we defined
\begin{align}
    a = B \sqrt{n} /\omega, \label{eq:defn:a}
\end{align} 
which satisfies $a \geq 1$. 
\end{enumerate}

If the subroutine duration $t_{\rm int}$ is fixed there can be false negatives, because there are specific YES signal cases for which the qubit returns to $\ket{+}$. As such, at each shot we randomly, uniformly and independently draw both the transduction strength $\lambda \in [0,1]$ and the protocol duration $t_{\rm int} \in [0,L]$, where 
\begin{align}
 L \propto (B_{\min} \sqrt{n} \omega_{\min})^{-1/2}
 \label{eq:composition_low_window}
\end{align}
with a sufficiently large fixed constant of proportionality.

\subsubsection{Response at unknown phase}

We now show that averaging over $\lambda$ and $t_{\rm int}$ is sufficient to lower bound the detection probability by a positive constant. We write the qubit phase at maximum transduction strength (i.e. at $\lambda = 1$) as
\begin{align}
 \Phi(t_{\rm int}) = a\bigl(\sin[\omega t_{\rm int}+\phi]-\sin\phi\bigr) = 2a\sin(\omega t_{\rm int}/2)\cos(\phi+\omega t_{\rm int}/2).
 \label{eq:composition_low_phase}
\end{align}
At strength $\lambda$, the detection probability is $p_-(t_{\rm int},\lambda) = \sin^2[\lambda\Phi(t_{\rm int})]$. Averaging over the strength at fixed duration gives
\begin{align}
 \mathbb{E}_\lambda[p_-(t_{\rm int},\lambda)] = \int_0^1d\lambda\,\sin^2[\lambda\Phi(t_{\rm int})] = \frac{1}{2} - \frac{\sin[2\Phi(t_{\rm int})]}{4\Phi(t_{\rm int})},
 \label{eq:composition_low_strength_average}
\end{align}
which is at least $1/4$ when $|\Phi(t_{\rm int})| \geq 1$. Thus, once the qubit phase has magnitude at least one radian, randomizing the strength prevents the detection probability from being arbitrarily small due to false-negative returns to $\ket{+}$. 

We now consider separately $L < 2\pi/\omega$ and $L \geq 2\pi/\omega$. When $L < 2\pi/\omega$, if $|\Phi(t_{\rm int})| < 1$ then either the sine or cosine factor in Eq.~\eqref{eq:composition_low_phase} must have magnitude at most $(2a)^{-1/2}$. For the sine factor, because $0 \leq \omega t_{\rm int} < 2\pi$, the condition $|\sin(\omega t_{\rm int}/2)| \leq (2a)^{-1/2}$ requires
\begin{align}
 \omega t_{\rm int} \leq 2\arcsin[(2a)^{-1/2}] \qquad \text{or} \qquad \omega t_{\rm int} \geq 2\pi - 2\arcsin[(2a)^{-1/2}].
 \label{eq:composition_low_sine_times}
\end{align}
These are intervals near the two ends of $[0,2\pi/\omega]$, each of duration $2\arcsin[(2a)^{-1/2}]/\omega$. Adding their lengths gives a total duration of at most $4\arcsin[(2a)^{-1/2}]/\omega$. Since $t_{\rm int}$ is sampled uniformly from $[0,L]$, dividing this duration by $L$ shows that the probability of meeting either condition in Eq.~\eqref{eq:composition_low_sine_times} is at most
\begin{align}
 \frac{4\arcsin[(2a)^{-1/2}]}{\omega L} \leq \frac{2\pi}{L\sqrt{B \sqrt{n} \omega}},
 \label{eq:composition_low_small_phase}
\end{align}
where we used the fact that $\arcsin x \leq \pi x/2$ for $0 \leq x \leq 1$ and the definition of $a$ in Eq.~\eqref{eq:defn:a}. The same bound holds for the cosine factor. Since $B \geq B_{\min}$ and $\omega \geq \omega_{\min}$, choosing a sufficiently large fixed constant in $L$ makes the combined probability that either factor is small at most $1/2$. Thus, $|\Phi(t_{\rm int})| \geq 1$ for at least half of the durations, and the strength-averaged detection probability is at least $1/4$ for each of them. Hence,
\begin{align}
 \frac{1}{L}\int_0^Ldt_{\rm int}\,\mathbb{E}_\lambda[p_-(t_{\rm int},\lambda)] = \Omega(1).
 \label{eq:composition_oscillatory_integral}
\end{align}

Next, we consider $L \geq 2\pi/\omega$. We consider the average over one complete signal period, $L = 2\pi/\omega$, and condition on $\lambda \geq 3/4$, which occurs with probability $1/4$. Changing variables to $v = \sin(\omega t_{\rm int}+\phi)$, we can write $dt_{\rm int} = |dv|/(\omega\sqrt{1-v^2})$ so that
\begin{align}
 \frac{\omega}{2\pi}\int_0^{2\pi/\omega}dt_{\rm int}\,p_-(t_{\rm int},\lambda) = \frac{1}{\pi}\int_{-1}^{1}dv\,\frac{\sin^2[\lambda a(v-\sin\phi)]}{\sqrt{1-v^2}} \geq \frac{1}{\pi}\int_{-1}^{1}dv\,\sin^2[\lambda a(v-\sin\phi)].
\end{align}
The inequality follows because $1/\sqrt{1-v^2} \geq 1$ and the sine squared is nonnegative. Then,
\begin{align}
 \int_{-1}^{1}dv\,\sin^2[\lambda a(v-\sin\phi)] = 1 - \frac{\sin(2\lambda a)}{2\lambda a}\cos[2\lambda a\sin\phi] \geq \frac{1}{3},
\end{align}
where we used $\lambda a \geq 3/4$. Thus, for $L = 2\pi/\omega$ and these strengths, the average detection probability is at least $1/(3\pi)$. To extend the bound to any $L > 2\pi/\omega$, note that at fixed $\lambda$, the detection probability repeats after one complete oscillation,
\begin{align}
 p_-(t_{\rm int}+2\pi/\omega,\lambda) = p_-(t_{\rm int},\lambda).
\end{align}
Each additional complete oscillation therefore contributes the same amount to the time integral. The average over all complete oscillations is still at least $1/(3\pi)$ when $\lambda\geq3/4$. There may be a final interval shorter than one complete oscillation, but its inclusion increases the total length by less than a factor of two, while its contribution to the integral is nonnegative. Consequently, the average detection probability over $[0,L]$ is still bounded below by a positive constant for these strengths. Since they occur with probability $1/4$, averaging over the strength also gives a constant detection probability.

Combining the two regimes $L < 2\pi/\omega$ and $L \geq 2\pi/\omega$, one shot therefore detects any low-frequency YES signal with constant probability at any phase. A constant number of shots with independent draws of $\lambda$ and $t_{\rm int}$ gives success probability at least $2/3$. Each shot takes at most $L$, so the total duration is $O(L)$. Using $\kappa = \Theta(\sqrt{n})$ for $n\geq1$ gives
\begin{align}
 \tau = O\!\left(\frac{1}{\sqrt{B_{\min}\kappa\omega_{\min}}}\right),
\end{align}
which is the runtime reported in Eq.~\eqref{eq:protocol:low_frequency} of the main text.

\subsubsection{Occupation constraint}

We must also show that the occupation constraint is respected for every input subject to Eq.~\eqref{eq:resource}, including frequencies above the low-frequency regime. We use the dressed SWAPs as in Sec.~\ref{sec:transduction} of the main text to transfer signal-induced motion to vacuum auxiliary oscillators. The segment duration between SWAPs is 
\begin{align}
 T \leq \frac{\sqrt{n}}{2\max\{B_{\min},|\Delta\omega|\}}.
\end{align}
At any time during a segment, the displacement accumulated since its start has magnitude $|\gamma| \leq BT \leq \sqrt{n}/2$ on every signal that is subject to the occupation constraint. Together with $|\alpha| \leq \sqrt{n}/2$, this gives
\begin{align}
 \langle\hat{n}\rangle \leq (|\alpha|+|\gamma|)^2 \leq n,
\end{align}
as required.

\subsection{Subroutine for the large-amplitude regime}\label{app:strong_displacement}

Here, we give the subroutine that detects any YES signal in the large-amplitude regime, i.e. for any $B \geq |\Delta\omega|$. 

We assume $n\geq1$. The subroutine consists of three steps: 
\begin{enumerate}
    \item Initialization: We wait for a randomly chosen time $t_{\rm wait}$ which is drawn from a uniform distribution $[0,2\pi/\omega_{\min}]$. This varies the signal phase that is seen by the sensor. After the random wait, the CV sensor is reset and initialized in a squeezed-vacuum probe $\ket{\psi}$ along $\hat{p}$. The squeezing amplitude $r \geq 0$ is chosen such that $\sinh^2(r) = n/4$ with $n$ the prescribed occupation budget. 
    \item Acquisition: We tune the oscillator to the center of the frequency band, $\omega_c = (\omega_{\min}+\omega_{\max})/2$, using the control
    \begin{align}
     \hat{K} = \omega_c \hat{n}. 
    \end{align}
    The sensor is exposed to the signal for an interrogation duration
    \begin{align}
        t_{\rm int} = e^{-r}/|\Delta\omega|. 
    \end{align}
    In the interaction picture with respect to $\hat{K}$, the signal displaces the squeezed state by $\gamma$. For an interrogation beginning at $s_i$, the displacement amplitude is given in Eq.~\eqref{eq:seq_beta_exact} with $\omega_j = \omega_c$. 
    \item Post-acquisition: We apply a SWAP between the CV sensor and an auxiliary oscillator. On the auxiliary oscillator we then undo the phase rotation $\omega_c t_{\rm int}$, and measure if the probe has returned to its initial state $\ket{\psi}$. The squared overlap between $\ket{\psi}$ (which is the outcome for NO cases) and the displaced state (which occurs for YES cases) is 
    \begin{align}
     |c_\omega|^2 = \left| \bra{\psi}e^{\gamma\hat{a}^\dagger-\gamma^*\hat{a}}\ket{\psi} \right|^2 = \exp\!\left[ -e^{2r}(\Im\gamma)^2-e^{-2r}(\Re\gamma)^2 \right].
     \label{eq:seq_squeezed_overlap}
    \end{align}
    An outcome orthogonal to $\ket{\psi}$ confirms that a signal is present, with probability $1-|c_\omega|^2$. 
\end{enumerate}

\subsubsection{Frequency coverage and unknown phase}

We now show that the subroutine successfully detects YES signals with $B \geq |\Delta\omega|$ by establishing that the detection probability is a positive constant for the interrogation duration $t_{\rm int}$. From Eq.~\eqref{eq:seq_squeezed_overlap}, we see that it suffices to require that $e^r|\Im\gamma| = \Omega(1)$. It also suffices to fix $B = |\Delta\omega|$. 

We first consider a signal that is initially in phase with the oscillator's reference rotation, $\omega s_i+\phi = 0 \;{\rm mod}\; 2\pi$. We can write $|\Im\gamma|$ as
\begin{align}
 |\Im\gamma| = B\left|\int_0^{t_{\rm int}}du\,\cos(\omega_{c}u)\cos(\omega u)\right| = B\left|\frac{1}{2}\int_0^{t_{\rm int}}du\,\cos[(\omega-\omega_{c})u] + \frac{1}{2}\int_0^{t_{\rm int}}du\,\cos[(\omega+\omega_{c})u]\right|.
 \label{eq:strong_filter}
\end{align}
We bound each of the two integrals in the last equality. For the first integral, note that the signal's frequency differs from the midpoint by at most $|\Delta\omega|/2$. Our choice $t_{\rm int} = e^{-r}/|\Delta\omega|$ therefore means that at every time $0 \leq u \leq t_{\rm int}$, the cosine's argument satisfies
\begin{align}
 \left|\omega-\omega_{c}\right|u \leq |\Delta\omega|t_{\rm int}/2 \leq 1/2.
\end{align}
Integrating this pointwise bound yields
\begin{align}
 \int_0^{t_{\rm int}}du\,\cos\!\left[\left(\omega-\omega_{c}\right)u\right] \geq t_{\rm int}\cos(1/2).
\end{align}
Evaluating the second integral gives
\begin{align}
 \int_0^{t_{\rm int}}du\,\cos\!\left[\left(\omega+\omega_{c}\right)u\right] = \frac{\sin[(\omega+\omega_{c})t_{\rm int}]}{\omega+\omega_{c}}.
\end{align}
If the sine argument satisfies $[\omega+\omega_{c}]t_{\rm int} \leq \pi$, the sine is nonnegative. The second integral is then nonnegative and cannot reduce the first contribution. If the sine argument satisfies $[\omega+\omega_{c}]t_{\rm int} \geq \pi$, using the fact $\sin(x) \geq -1$ and that the denominator is positive, we obtain
\begin{align}
 \frac{\sin[(\omega+\omega_{c})t_{\rm int}]}{\omega+\omega_{c}} \geq -\frac{1}{\omega+\omega_{c}} \geq -\frac{t_{\rm int}}{\pi}.
\end{align}
The last inequality follows by rearranging $(\omega+\omega_{c})t_{\rm int} \geq \pi$. Thus, whenever the second contribution is negative, its magnitude is at most $t_{\rm int}/(2\pi)$, so it subtracts at most $t_{\rm int}/(2\pi)$ from the first contribution. Combining the two bounds shows that the sum inside the absolute value is positive, giving
\begin{align}
 |\Im\gamma| \geq \frac{Bt_{\rm int}}{2}\left[\cos(1/2)-\frac{1}{\pi}\right] > \frac{Bt_{\rm int}}{4}.
 \label{eq:strong_filter_gap}
\end{align}

Next, we account for signals that are not initially in phase with the oscillator's reference rotation. For any phase $\phi$, the random wait shifts the phase by $\omega t_{\rm wait}$ and covers at least one signal period at every frequency in the band. For fixed $\omega$, $\Im\gamma$ depends sinusoidally on this phase. As such, the in-phase bound implies that $|\Im\gamma| = \Omega(Bt_{\rm int})$ over a fixed fraction of each signal period. Since $\omega/\omega_{\min} \geq 1$, complete periods occupy a fraction $\lfloor\omega/\omega_{\min}\rfloor/(\omega/\omega_{\min}) \geq 1/2$ of the waiting interval. As such, a fixed fraction of waiting times gives $|\Im\gamma| = \Omega(Bt_{\rm int})$ for any initial phase. Using $t_{\rm int} = e^{-r}/|\Delta\omega|$ we then obtain
\begin{align}
 e^r|\Im\gamma| = \Omega\!\left(\frac{B}{|\Delta\omega|}\right) = \Omega(1)
 \label{eq:strong_random_phase}
\end{align}
for $B\geq|\Delta\omega|$. By Eq.~\eqref{eq:seq_squeezed_overlap}, the detection probability averaged over the random wait is therefore bounded below by a positive constant. A constant number of shots with independent random waits therefore gives success probability at least $2/3$.

Each shot requires interrogation time $t_{\rm int}$ and waiting time at most $2\pi/\omega_{\min}$. Since $\sinh^2r = n/4$ gives $e^r = \Theta(\sqrt{n})$ for $n \geq 1$, the total duration is
\begin{align}
 \tau = O\!\left(\frac{1}{\sqrt{n}\,|\Delta\omega|} + \frac{1}{\omega_{\min}}\right).
 \label{eq:strong_duration}
\end{align}

In the combined protocol, this subroutine is applied only to the part of $\Delta\omega$ above $B_{\min}\sqrt{n}$. The frequency-response bound requires only that the target interval has width at most $|\Delta\omega|$. We can therefore choose $\omega_{c}$ at the midpoint of this narrower interval and use its minimum frequency in the random waiting time, keeping $t_{\rm int} = e^{-r}/|\Delta\omega|$. For $|\Delta\omega| \geq B_{\min}$, Eq.~\eqref{eq:strong_duration} then gives
\begin{align}
 \tau = O\!\left(\frac{1}{B_{\min}\sqrt{n}}\right) = O\!\left(\frac{1}{B_{\min}\kappa}\right).
 \label{eq:strong_duration_main}
\end{align}
This is the duration reported in Eq.~\eqref{eq:protocol:large_amplitude} of the main text.

\subsubsection{Occupation constraint}

We now verify that the large-amplitude subroutine satisfies the occupation constraint for any permitted signal. Recall that Eq.~\eqref{eq:resource} applies under NO signals, and to YES signals only when $B_{\min} \leq B\leq|\Delta\omega|$. 

We begin with the random wait, during which the sensor remains exposed to the signal. We divide the wait into segments of duration at most $t_{\rm wait}$. Each segment begins with the sensor in the vacuum and ends by swapping its state into a vacuum auxiliary oscillator. The sensor's displacement magnitude is therefore at most $Bt_{\rm wait}$, with the mean occupation satisfying
\begin{align}
 \langle\hat{n}\rangle = |\gamma|^2 \leq B^2t_{\rm wait}^2 \leq e^{-2r} \leq 1 \leq n.
\end{align}
We also perform a SWAP after the final, possibly shorter segment, so that the squeezed-probe preparation begins from the vacuum. 

Next, we consider the interrogation. At any time between $s_i$ and $s_f$, the elapsed interrogation time is at most $t_{\rm wait}$. As such, Eq.~\eqref{eq:seq_beta_exact} bounds the displacement magnitude by $Bt_{\rm wait}$. The mean occupation therefore satisfies
\begin{align}
 \langle\hat{n}\rangle \leq \frac{n}{4} + B^2t_{\rm wait}^2.
 \label{eq:strong_interrogation_occupation}
\end{align}
Since $B \leq |\Delta\omega|$ and $t_{\rm wait} = e^{-r}/|\Delta\omega|$, the signal-induced occupation is at most $e^{-2r}$. Our choice $\sinh^2r = n/4$ gives $e^{2r} = n + 2 -e^{-2r} \geq n + 1$ for $r \geq 0$. Thus,
\begin{align}
 \langle\hat{n}\rangle \leq \frac{n}{4} + e^{-2r} \leq \frac{n}{4} + \frac{1}{n+1} \leq n,
 \label{eq:strong_occupation}
\end{align}
where the last inequality uses $n \geq 1$. The occupation constraint is therefore respected at every time during the random wait and during the interrogation.

\subsection{Combining the sensing subroutines}

Finally, for signals outside both the low-frequency and large-amplitude regimes, the the QSS-D subroutine given in Sec.~\ref{sec:qss_d} detects YES signals. 

To combine the subroutines, we simply run the low-frequency subroutine of Sec.~\ref{app:sensing_composition} first, the strong-signal subroutine of Sec.~\ref{app:strong_displacement} second, and the main-text QSS-D subroutine third. We omit any subroutine whose detection regions are empty. In particular, when $|\Delta\omega|<B_{\min}$ the detection region for QSS-D is empty, so it is skipped. In this case, every YES signal has amplitude $B\geq B_{\min}>|\Delta\omega|$, so the interrogation duration of the strong-signal subroutine can be shortened from $t_{\rm int} = e^{-r}/|\Delta\omega|$ to $t_{\rm int} = e^{-r}/B_{\min}$.

Each subroutine begins with resetting the CV sensor and all auxiliary degrees of freedom. If any subroutine detects a signal, we output YES and terminate. Otherwise, we output NO. Every YES signal is covered by at least one subroutine. Only QSS-D can produce a false positive because for NO signals, the low-frequency and large-amplitude subroutines never report YES. The combined protocol therefore succeeds with probability at least $2/3$. 

All detection guarantees are uniform in the phase at the start of its stage. As such, random durations in earlier stages do not change the success bound. Periodic SWAPs into new or reset vacuum auxiliary oscillators also protect the sensor during gaps between stages. Since there are at most three stages, their summed duration has the same scaling as the longest stage. Combining Eqs.~\eqref{eq:protocol:low_frequency},~\eqref{eq:strong_duration_main}, and~\eqref{eq:qss_d_runtime} gives
\begin{align}
 \tau = \widetilde{O}\!\left(
 \max\!\left\{
 \frac{1}{B_{\min}\kappa}\sqrt{\left\lceil\frac{|\Delta\omega|}{B_{\min}\kappa}\right\rceil}, \frac{1}{\sqrt{B_{\min}\kappa\omega_{\min}}}
 \right\}
 \right).
 \label{eq:composition_total_duration}
\end{align}
The tilde suppresses polylogarithmic factors in $|\Delta\omega|/(B_{\min} \sqrt{n} )$. All interrogation and waiting times are included. This matches the stronger of the GHL-D and HL-LF lower bounds up to polylogarithmic factors for $n \geq 1$.

\section{Proof of the discrete Grover-Heisenberg Limit for Displacements}\label{app:discrete_ghld}

In this section we establish Theorem~\ref{thm:discrete_ghld}. Our proof strategy uses the same short-segment overlap argument of Sec.~\ref{app:universal}. Instead of integrating over the frequency interval, we sum over a subset of $N_{\rm sep}$ candidate frequencies that are pairwise separated by at least $B_{\min}\kappa$.

We begin by fixing $B = B_{\min}$ and a phase $\phi$. As in Sec.~\ref{app:universal} we denote the interaction-picture states by $\ket{\psi}$ and $\ket{\psi_\omega(t)}$, the overlap by $c_\omega(t)$, and the constant $\delta = 1 - \sqrt{8/9}$. Success probability of at least $2/3$ requires $|1-c_\omega(\tau)| \geq \delta$ for any candidate frequency $\omega$ in the set. The pointwise bound of Eq.~\eqref{eq:tau_narrowband}, which uses only the NO-case occupation constraint, gives $B_{\min}\kappa\tau \geq \delta$. This proves the theorem when $N_{\rm sep} = 1$. When $N_{\rm sep} \geq2 $, the separation of two selected candidates implies $|\Delta\omega| \geq B_{\min}\kappa>B_{\min}$. The minimum-amplitude YES trajectories therefore satisfy Eq.~\eqref{eq:resource}, giving $\|\dot{\psi}_\omega(t)\| \leq B_{\min}\kappa$ as required by the short-segment argument.

\subsection{Separated-frequency bound}

Let $\mathcal{S}$ contain $N_{\rm sep}$ candidate frequencies separated by at least $B_{\min}\kappa$. For a time-dependent function $f(t)$, we denote its Fourier transform with the time origin at the segment midpoint as
\begin{align}
 F(\omega) = \int_{s_i}^u dt\,e^{i\omega[t-(s_i+u)/2]}f(t).
\end{align}
From Plancherel's identity we have that $\int_{\mathbb{R}}d\omega\,\|F(\omega)\|^2 = 2\pi\int_{s_i}^u dt\,\|f(t)\|^2$. Differentiating $F(\omega)$ with respect to frequency and applying Plancherel gives
\begin{align}
 \int_{\mathbb{R}}d\omega\,\|\partial_\omega F(\omega)\|^2 = 2\pi\int_{s_i}^u dt\,\left[t-\frac{s_i+u}{2}\right]^2\|f(t)\|^2 \leq \frac{(u-s_i)^2}{4}\int_{\mathbb{R}}d\omega\,\|F(\omega)\|^2.
\end{align}

To relate the discrete frequency case to the frequency integrals, we surround each candidate $\omega$ by an interval of width $B_{\min}\kappa$. Differentiating the squared norm and applying Cauchy-Schwarz gives $|\partial_\omega\|F\|^2| \leq 2\|F\|\|\partial_\omega F\|$. Averaging over the interval therefore gives
\begin{align}
 \|F(\omega)\|^2 \leq \frac{1}{B_{\min}\kappa}\int_{\omega-B_{\min}\kappa/2}^{\omega+B_{\min}\kappa/2}d\nu\,\|F(\nu)\|^2 + 2\int_{\omega-B_{\min}\kappa/2}^{\omega+B_{\min}\kappa/2}d\nu\,\|F(\nu)\|\|\partial_\nu F(\nu)\|.
\end{align}
Summing over candidate frequencies, applying Cauchy-Schwarz to the second term, and using the Plancherel bounds above yields
\begin{align}
 \sum_{\omega\in\mathcal{S}}\left\|\int_{s_i}^u dt\,e^{i\omega t}f(t)\right\|^2 \leq 2\pi\left(u - s_i + \frac{1}{B_{\min}\kappa}\right)\int_{s_i}^u dt\,\|f(t)\|^2.
 \label{eq:discrete_sampling}
\end{align}
Note that a sharper sampling bound can also be obtained from the Montgomery-Vaughan mean-value theorem~\cite{MontgomeryVaughan1974}.

We apply Eq.~\eqref{eq:discrete_sampling} to the auxiliary vector $\ket{A_\omega(u)}$ of Eq.~\eqref{eq:ghld_auxiliary_vector}. Expanding the cosine into two exponentials, applying Eq.~\eqref{eq:discrete_sampling} separately to $\mathcal{S}$ and $-\mathcal{S}$, and using the NO-case bound $\|\hat{x}(t)\ket{\psi}\| \leq \kappa$ gives
\begin{align}
 \sum_{\omega\in\mathcal{S}}\|A_\omega(u)\|^2 \leq 2\pi\kappa^2\left(u-s_i+\frac{1}{B_{\min}\kappa}\right)(u-s_i),
 \label{eq:discrete_auxiliary_squared}
\end{align}
where we combined the two exponential contributions using $\|(v+w)/2\|^2 \leq (\|v\|^2+\|w\|^2)/2$. For $u-s_i \leq T = (B_{\min}\kappa)^{-1}$, Cauchy-Schwarz then yields
\begin{align}
 \sum_{\omega\in\mathcal{S}}\|A_\omega(u)\| \leq \kappa\sqrt{\frac{4\pi N_{\rm sep}(u-s_i)}{B_{\min}\kappa}}.
 \label{eq:discrete_auxiliary_sum}
\end{align}

The integration-by-parts bound of Eq.~\eqref{eq:dotc_omega_leq} applies at every selected frequency on any segment from $s_i$ to $s_f$, with $s_f-s_i \leq T$. Summing that bound over $\mathcal{S}$ and applying Eq.~\eqref{eq:discrete_auxiliary_sum} gives
\begin{align}
 \sum_{\omega\in\mathcal{S}}|\Delta c_\omega| \leq \sqrt{4\pi N_{\rm sep}B_{\min}\kappa T}\left(1+\frac{2}{3}B_{\min}\kappa T\right) = \frac{5}{3}\sqrt{4\pi N_{\rm sep}}.
 \label{eq:discrete_segment_progress}
\end{align}

Next, we perform the telescoping. We divide the protocol into $q = \lceil\tau/T\rceil$ segments, with a last segment that may be shorter than $T$. Using the overlap increments $\Delta c_{\omega,j}$ of Eq.~\eqref{eq:telescoping}, the required distinguishability and the triangle inequality give
\begin{align}
 \delta N_{\rm sep} \leq \sum_{j=0}^{q-1}\sum_{\omega\in\mathcal{S}}|\Delta c_{\omega,j}| \leq \frac{5}{3}q\sqrt{4\pi N_{\rm sep}}.
 \label{eq:discrete_total_progress}
\end{align}
From the pointwise bound $B_{\min}\kappa\tau \geq \delta$ we have
\begin{align}
 q \leq B_{\min}\kappa\tau+1 \leq (1+\delta^{-1})B_{\min}\kappa\tau.
 \label{eq:discrete_segment_count}
\end{align}
Combining these inequalities gives $\tau = \Omega(\sqrt{N_{\rm sep}}/(B_{\min}\kappa))$, establishing Eq.~\eqref{eq:discrete_ghld}.

\subsection{Equally spaced candidates}

For the uniform grid of Eq.~\eqref{eq:discrete_uniform_grid} with $N_f \geq 2$, selected indices must differ by at least $\lceil B_{\min}\kappa/d\rceil$. Selecting every $\lceil B_{\min}\kappa/d\rceil$th candidate, starting at $\omega_1$, attains the largest possible separated subset. Hence
\begin{align}
 N_{\rm sep} = 1+\left\lfloor\frac{N_f-1}{\lceil B_{\min}\kappa/d\rceil}\right\rfloor.
 \label{eq:discrete_uniform_packing}
\end{align}
If $d \geq B_{\min}\kappa$, this is $N_f$. If $d < B_{\min}\kappa$, then $B_{\min}\kappa/d\leq\lceil B_{\min}\kappa/d\rceil<2B_{\min}\kappa/d$. Together with $|\Delta\omega| = (N_f-1)d$, these estimates give
\begin{align}
 N_{\rm sep} = \Theta\!\left(\min\!\left\{N_f,\,1+\frac{|\Delta\omega|}{B_{\min}\kappa}\right\}\right).
 \label{eq:discrete_uniform_packing_scaling}
\end{align}
Substituting this into Eq.~\eqref{eq:discrete_ghld} establishes Eq.~\eqref{eq:discrete_ghld_uniform}. 

\end{document}